%% file: main.tex
\documentclass[letterpaper,twocolumn,10pt]{article}
\PassOptionsToPackage{hyperfootnotes=false}{hyperref}
\usepackage{usenix}

\usepackage{xurl}
\usepackage{booktabs}
\usepackage{array}
\usepackage{needspace}
\usepackage{amsmath,amssymb}
\usepackage{amsthm}
\usepackage{graphicx}
\usepackage{placeins}
\usepackage{tikz}
\usetikzlibrary{arrows.meta,positioning,calc}
\usepackage[textsize=small]{todonotes}
\input{figures/thesis-palette}

\newtheorem{lemma}{Lemma}
\newtheorem{corollary}{Corollary}

\hypersetup{
  linkcolor=black,citecolor=black,urlcolor=black,
  pdftitle={Witnessing AI Execution: Location Assurance for Datacentre Workloads},
  pdfauthor={Eduardo Brito and Noa Zilberman}
}

\begin{document}
\raggedbottom

\date{}
\title{\Large \bf Witnessing AI Execution:\\
  Location Assurance for Datacentre Workloads%
  \thanks{Supported by ERA's Frontier AI Security Residency~(FASR).}}
\author{%
  \normalfont\large Eduardo Brito\textsuperscript{1,2}\qquad Noa Zilberman\textsuperscript{3}\\[0.35em]
  \normalfont\small \textsuperscript{1}\,Cybernetica AS, Estonia\\
  \normalfont\small \textsuperscript{2}\,University of Tartu, Estonia\\
  \normalfont\small \textsuperscript{3}\,University of Oxford, United Kingdom%
}
\maketitle

\begin{abstract}
\input{manuscript/abstract}
\end{abstract}

\section{Introduction}
\label{sec:introduction}
\input{manuscript/introduction}

\section{Problem Setting and Assurance Target}
\label{sec:target}
\input{manuscript/target}

\FloatBarrier
\section{System Concept and Trust Assumptions}
\label{sec:concept}
\input{manuscript/concept}

\FloatBarrier
\section{Witnessing an Execution}
\label{sec:design}
\input{manuscript/design}

\section{What the Evidence Establishes}
\label{sec:security}
\input{manuscript/security}

\FloatBarrier
\section{Prototype and Results}
\label{sec:evaluation}
\input{manuscript/evaluation}

\FloatBarrier
\section{Related Work}
\label{sec:related-work}
\input{manuscript/related-work}

\section{Limitations and Deployment}
\label{sec:limitations}
\input{manuscript/limitations}

\begin{figure*}[!t]
 \centering
 \includegraphics[width=\textwidth]{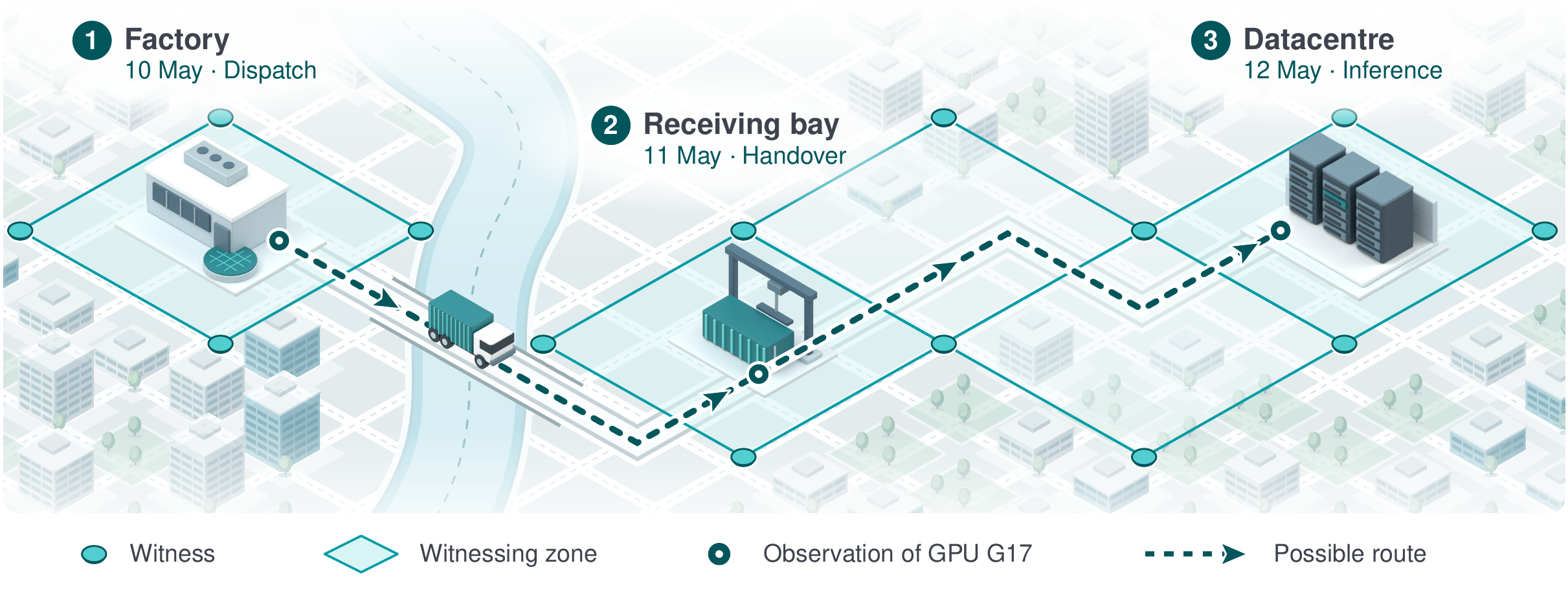}
 \caption{An illustrative journey of GPU~G17 through a city, extending
 the urban latticework of Brito et al.~\cite[Fig.~2]{brito2025decentralized}.
 The three observations place the chip at successive sites. The dashed
 line shows one possible route between them.}
 \label{fig:zone-history}
\end{figure*}

\section{Future Directions}
\label{sec:future}
\input{manuscript/future}

\section{Conclusion}
\label{sec:conclusion}
\input{manuscript/conclusion}

\FloatBarrier
\section*{Acknowledgements}
We thank ERA for providing the workspace and resources for this
research. Eduardo is especially grateful to his research manager,
Will Fowler, for his guidance throughout the residency and to his
ERA FASR colleagues for the discussions and exchange of ideas that
helped shape this work. We also thank Amodo Design and the SCC for
providing the experimental infrastructure and supporting the
laboratory work.

\paragraph{Use of AI tools.}
We used generative AI tools to assist with the literature
review, software development and analysis of experimental records.
The tools also assisted with drafting and editing the manuscript and
preparing figures.

\begingroup
\small
\bibliographystyle{plain}
\bibliography{references}
\endgroup

\FloatBarrier
\appendix
\input{manuscript/appendix}

\end{document}

%% file: figures/thesis-palette.tex
\definecolor{researchteal}{HTML}{009CA6}
\definecolor{researchcyan}{HTML}{59DCE1}
\definecolor{researchgrey}{HTML}{606575}
\definecolor{researchpalecyan}{HTML}{D8F5F5}
\definecolor{researchpanelfill}{HTML}{F5FDFD}
\definecolor{researchborder}{HTML}{B0B2BA}
\definecolor{researchcyandark}{HTML}{3E9A9E}
\definecolor{researchgreydark}{HTML}{3E424C}
\definecolor{researchtealdark}{HTML}{00565B}

%% file: manuscript/abstract.tex
As AI systems become more capable, oversight of the physical infrastructure
on which they depend offers an important means of managing the risks they
pose. Verifying where advanced accelerators are deployed can help detect
diversion and support compliance with restrictions on access to computing
capacity. However, an operator could retain approved hardware at an
inspected facility while performing the computation elsewhere. Oversight
of AI model deployment therefore also requires evidence of which processors
performed a particular computation and where they remained throughout
execution.

We present a protocol that binds attested execution records to independently
verifiable physical observations. We derive conditions under which discrete
measurements establish continuous processor residence within an approved
region and investigate their practical implications through a preliminary
experimental evaluation. By establishing evidence requirements in advance,
this approach could enable operators to continuously demonstrate compliance
with agreed location restrictions and allow independent assessors to verify
those claims during or after execution. More broadly, interoperable
and cryptographically verifiable location credentials could support
verifiable histories of physical assets and
computational activities, providing a foundation for digital trust across
operators and jurisdictions.

%% file: manuscript/introduction.tex
As advanced AI systems become more widely available, their dependence
on physical infrastructure offers a starting point for independent
oversight~\cite{heim2024cloud,harack2025verification}. Verifying where
advanced accelerators are deployed can help detect diversion.

Yet inspections can mislead. A March 2026 US indictment alleges
that inspectors saw dummy servers
bearing serial-number labels from diverted equipment~\cite{doj2026diversion}.
The proposed US Chip Security Act lists location verification as a
safeguard against diversion~\cite{us2026chipsecurity,cbo2026chipsecurity}.
In November 2026, NVIDIA also announced that non-US neocloud providers
would have to use Fleet Intelligence to check GPU identity and location
for US Bureau of Industry and Security (BIS) audits~\cite{nvidia2026exportcompliance}.

The strategic value of these chips, however, lies in the computations
they enable. Consider, for example, a model approved for use at a facility
because of its physical safeguards~\cite{nevo2024weights}. A provider
could keep the approved hardware there yet return a result computed elsewhere.
To check where the model ran, an assessor must therefore establish
which processors produced the result and where they were throughout
execution.

In practice, the operator knows where it schedules work, while a
regulator may have to reconstruct that decision months later.
\emph{Can the regulator
establish that the operator violated its obligations?} By specifying in
advance what operators must record for each run, an agreement can shift
the burden of producing evidence and change the question.
\emph{Can the operator continuously demonstrate that it satisfies its
obligations?}

We study how an independent assessor can check a registered inference
during or after execution. To do so, we combine secure positioning and remote
attestation~\cite{capkun2006secure,rfc9334,dhar2020proximitee,ozga2022synergia}
to link location observations to execution records. We report
preliminary results from a laboratory prototype, with the longer-term
goal of verifying which GPU produced a result and where it remained
throughout execution in a live datacentre. Extending oversight to all
activity at a site would also require a way to detect unregistered runs.

More broadly, cryptographically verifiable location credentials could
extend digital trust infrastructure to claims about the physical world.
As such credentials become interoperable, institutions could establish
verifiable histories of hardware deployment and computational activity
across operators and jurisdictions, supporting new forms of independent
oversight and accountability.

We make the following contributions.
\begin{itemize}
 \item We link a registered workload and its output to observations
 from fixed witnesses. Given a trusted execution path and a verified
 physical attachment, we derive a sufficient condition for these
 discrete observations to establish processor residence throughout
 the run.
 \item Under weaker clock assumptions, the same observations admit a
 position outside the approved region. We also show how a geometric
 check prevents false support in constructed cases with one faulty
 measurement source.
 \item We replay evidence collected during inference to check its
 association with completed requests and measure how renewal delays
 limit location coverage.
\end{itemize}

The remainder of the paper is structured as follows.
Sections~\ref{sec:target} and~\ref{sec:concept} define the claim and
the witnessing arrangement. Sections~\ref{sec:design} and~\ref{sec:security}
present the protocol and establish when its evidence supports the claim.
Section~\ref{sec:evaluation} then evaluates the prototype.
Sections~\ref{sec:related-work} and~\ref{sec:limitations} discuss related
work and deployment. Section~\ref{sec:future} considers how witnessing
zones could work across jurisdictions, and Section~\ref{sec:conclusion}
concludes.

%% file: manuscript/target.tex
Suppose an oversight body requires an operator to keep a designated
GPU in an approved hall and an AI provider to run a sensitive model
there. The GPU could sit idle while another site handles the requests.
How can an assessor check both obligations?

\subsection{What location records establish}

BIS guidance recommends written attestations from datacentres and
suggests site visits or third-party audits to confirm
them~\cite{bis2025diversionguidance}. The proposed US Chip Security
Act (H.R.~3447) lists periodic inventories and ping-based location
checks as possible anti-diversion measures~\cite{us2026chipsecurity,cbo2026chipsecurity}.
An inventory can identify equipment at a site during a visit.
Establishing that it stayed there between visits requires evidence
of continuity, including idle periods.

For workloads, the relevant interval is the execution itself.
Anthropic's 2025 report on AI Safety Level~3, for example, describes
controls that deployment partners must implement to protect model
weights~\cite{anthropic2025asl3report}. When approval depends on a
facility's safeguards, an assessor also needs to link each result to
the hardware that produced it there.

The precision required of that evidence depends on the agreement.
In financial services, for example, Article~30(2)(b) of the EU Digital
Operational Resilience Act (DORA) requires covered contracts to specify
the regions or countries of service provision and data processing,
including storage, with advance notice of proposed changes. For services
supporting critical or important functions, Article~30(3)(e) also
requires ongoing monitoring rights, including audits by an appointed
third party~\cite{eu2022dora,ec2024doraRegister}. Geographic confinement
also features in the European Commission's Cloud Sovereignty Framework
for public procurement~\cite{ec2025sovereignty,ec2026sovereignprocurement}.

Cloud providers already offer geographic controls for
inference~\cite{aws2026crossregion,googleAIServiceTerms,microsoft2026foundryregions}.
For cross-region inference in Amazon Bedrock, customers can select a
geography and check the processing region in CloudTrail~\cite{aws2026crossregion}.
This may suffice for a regional restriction if the agreement accepts
the provider's records.

Consider, however, GPU~G17 in Figure~\ref{fig:assurance-relationships}.
An AWS region spans several datacentres~\cite{awsRegionsAndZones}.
Suppose an inventory places G17 in hall~$Z$ and the log identifies
the expected region. Both records can be accurate even if a GPU in
another hall in that region produced the result.

Even detailed logs raise a question of trust. CloudTrail's optional
signed digests reveal changes after delivery~\cite{awsCloudTrailIntegrity},
yet the provider controls the original record. An oversight body
can specify what independent evidence of physical location it requires
and how providers must report it. A common, machine-readable format
then lets assessors automate the same checks across providers, even
when their internal logs differ.

\subsection{Who produces and checks the evidence?}

\begin{figure*}[!t]
 \centering
 \includegraphics[width=\textwidth]{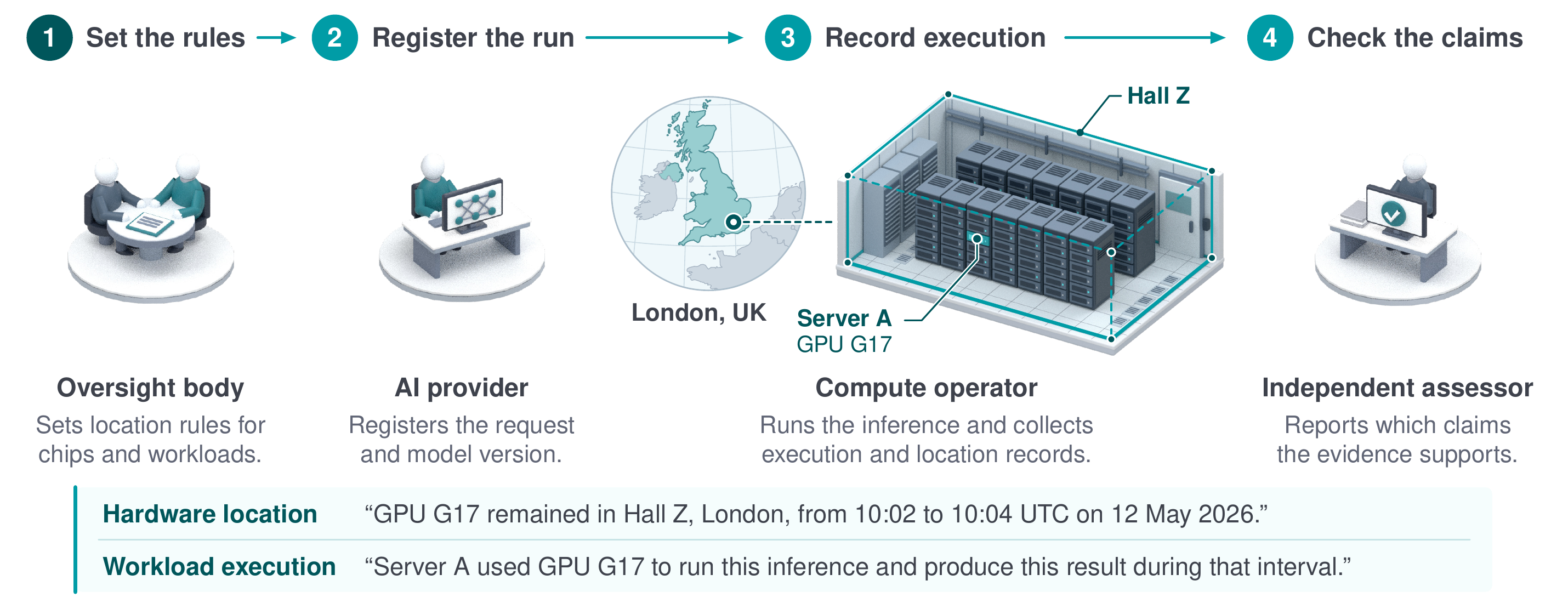}
 \caption{The assessor checks whether GPU~G17 remained in hall~$Z$
 throughout the run and whether it helped produce the result.}
 \label{fig:assurance-relationships}
\end{figure*}

In Figure~\ref{fig:assurance-relationships}, the oversight body sets
the boundary and approves evidence sources. In the terminology of
RFC~9334, it acts as the \emph{relying party}~\cite[Sec.~4.1]{rfc9334}.
A model owner or customer can also take this role.

The AI provider registers the request and model version for each
attempt so that missing submissions can be identified.

The compute operator then runs the inference on server~$A$ and records
where GPU~G17 was (\emph{hardware location}). The provider uses
execution records to link G17 to the returned result
(\emph{workload execution}). One organisation may perform both roles.

Finally, the oversight body's independent assessor checks each claim
against agreed rules and references. This \emph{appraisal} can establish
G17's location even when the chip is idle. Since the provider and
operator may collude, the assessor needs physical observations outside
their joint control.

\Needspace{10\baselineskip}
\subsection{The workload location claim}
\label{sec:claim}

To establish \emph{workload location}, the assessor must link the
execution records to location evidence covering the same processors
throughout the run. The combined claim is as follows.

\begin{quote}
The identified CPU/GPU processors performed this registered inference
attempt on the declared input and produced the returned output.
Throughout the covered execution interval, they remained within the
approved physical region.
\end{quote}

We write $C=(E,\mathcal H,Z,I)$. The pair $E=(E_0,y)$ combines the
registered computation $E_0$ with a commitment $y$ to the returned output, and
$\mathcal H$ is the nonempty set of participating processors in one
enrolled assembly. The approved physical region is $Z$, and the interval
$I=[t_s,t_e]$ must cover execution from start to completion on the reference
clock, allowing for uncertainty in the recorded times. Registration
identifies the request and its fresh attempt and fixes the procedure and
its starting state, including the model configuration and declared inputs.
It also specifies when execution counts as complete. If an attempt
on G17 fails and a retry succeeds on another GPU, the assessor needs
location evidence for that second GPU during the retry.

For an actual execution trace $\tau$, let
$\mathsf{Exec}_{\tau}(E,\mathcal H,I)$ mean that the registered operations
on $\mathcal H$ produced an output matching $y$ and satisfied the completion
rule, with their start and completion in $I$. Let $\operatorname{pos}_{\tau}(h,t)$
denote the physical position of processor $h$ at time $t$ in that trace.
The claim is true when
\begin{equation}
\begin{aligned}
 \mathsf{True}(C,\tau)\ \Longleftrightarrow\;&
 \mathsf{Exec}_{\tau}(E,\mathcal H,I)\ \land\\
 &\forall h\in\mathcal H,\ \forall t\in I,\
       \operatorname{pos}_{\tau}(h,t)\in Z.
\end{aligned}
\label{eq:claim-truth}
\end{equation}
The first line ties the result to the processors in $\mathcal H$.
The second places every one of them inside $Z$ throughout $I$.

In appraisal, the assessor reports \emph{supported} when the evidence
justifies the claim over all of $I$, and \emph{contradicted} when
trustworthy evidence establishes an incompatible fact. When records are
missing or conflict, the finding can be \emph{inconclusive}. In each case,
the assessor records the reasons and time coverage for later review.

The location condition in Equation~\eqref{eq:claim-truth} applies at
every instant of execution. How can an assessor check it when physical
measurements are available only at discrete times?
Section~\ref{sec:concept} introduces the witnessing arrangement we use
to address this question.

%% file: manuscript/concept.tex
Our approach combines physical measurements with hardware attestation
to establish where a computation took place. Its reliability depends on
how the measurement infrastructure is deployed and governed, as well as
the assumptions connecting physical observations to the execution of
a workload.

\begin{figure*}[!t]
 \centering
 \resizebox{\textwidth}{!}{\input{figures/witness-hall-and-assembly}}
 \caption{Illustrative sensing arrangement around an H100 reference
 installation~\cite{nvidia2023h100facility}. Fixed witnesses
 $W_1$--$W_4$ measure a responder $S$ attached to assembly $A$ in hall
 $Z$. The cutaway shows the intended sensor-to-processor protection
 boundary. Sensor placement and hall geometry are schematic.}
 \label{fig:architecture}
\end{figure*}

\subsection{The assembly and its site reference}

The oversight body defines the approved region~$Z$. To check
compliance with that boundary, we use a \emph{witnessing zone},
a set of fixed measurement devices operating under common rules for
surveying and maintenance~\cite{brito2025decentralized}.
In Figure~\ref{fig:architecture}, these \emph{witnesses} bound their
distances to a \emph{responder} $S$ attached to server~$A$. One
responder can cover a whole assembly, such as an NVIDIA DGX H100
with two CPUs and eight GPUs~\cite{nvidiaH100systemguide}, if its
separation from each processor stays within a known limit.

Moving the server and witnesses together would preserve their relative
distances. An independent survey therefore ties the witnesses to the
named facility by locating them relative to the hall boundary. These
positions must remain valid throughout the run.

Combining distance bounds from several known positions is a form of
multilateration. Internet landmarks can serve this purpose for a broad
geographic region~\cite{feldgoise2026tracking,ider2026geofindr}.
For a hall-level claim, however, the combined bounds must rule out
every processor position outside the approved boundary after accounting
for measurement error and responder attachment. An extra metre of
free-space separation adds only about $6.7$\,ns to the round-trip
propagation time, so an allowance of $1$\,$\mu$s corresponds to about
150\,m of distance slack. Indirect routing and queueing can therefore
leave Internet-based bounds too loose to distinguish adjacent
halls~\cite{wong2007octant}.

Local witnesses let us characterise short links on site and constrain
the responder from several directions. A witness outside the room can
also contribute if the combined bounds establish containment. The signed
observations can travel over the Internet for appraisal.

In Figure~\ref{fig:architecture}, four witnesses can serve several
assemblies, each with its own responder. We place the witnesses at
different heights so that they do not all lie in one plane. Otherwise,
a point and its reflection across that plane would have identical
distances to every witness. Placement must
also account for obstructions such as cabinets and allow maintenance
access~\cite{nvidia2023h100facility,equinixInstallationGuidelines}.

\subsection{Bounding processor location}

A witness times the reply to a fresh challenge. If the enrolled
responder must receive the challenge before replying, half the
round-trip time multiplied by the maximum propagation speed bounds
their separation in the ideal timing model. Any deduction for processing
delay requires a justified lower bound on that delay.

Since the measurement provides an upper bound, the responder may
lie anywhere within that distance of the witness. Allowing for timing
and survey error gives a ball centred on each surveyed witness.
For bounds valid at the same instant $t$, the responder lies in the
intersection $\mathcal R_t$ of these balls~\cite{capkun2006secure}.
The assessor includes positions outside $Z$ when computing $\mathcal R_t$.
An empty intersection indicates inconsistent observations.

\begin{figure*}[!t]
 \centering
 \includegraphics[width=.90\textwidth]{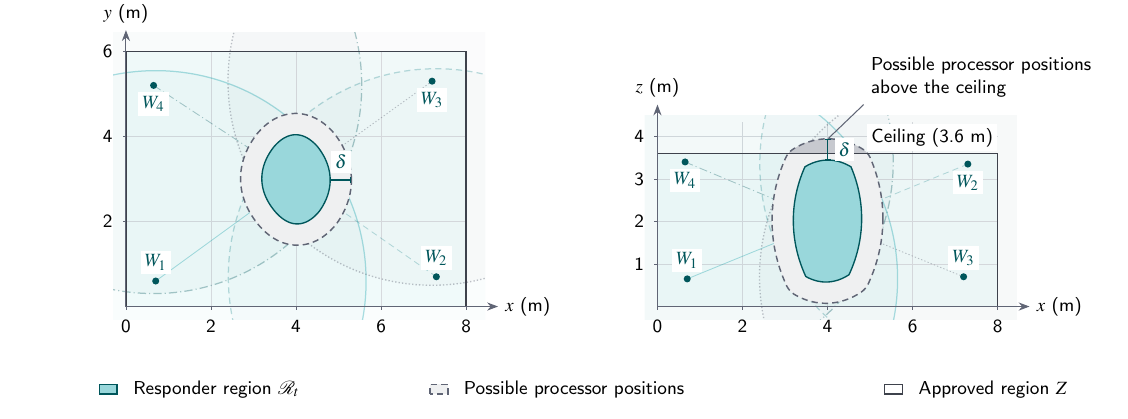}
 \caption{In both views, the discs represent
 individual balls and teal shows the projection of their 3D intersection
 $\mathcal R_t$. The dashed outline includes the attachment allowance $\delta$.}
 \label{fig:geometry-projections}
\end{figure*}

At enrolment, an inspector bounds the separation between the responder's
measurement point and each participating processor by~$\delta$.
As long as the attachment and processor identities remain valid,
expanding $\mathcal R_t$ by $\delta$ in every direction encloses all
possible processor positions. In Figure~\ref{fig:geometry-projections},
the dashed outline fits within the hall's footprint. The front view
shows it extends above the ceiling, so processor containment remains
uncertain.

The same evidence can support claims at different scales. If the
processor region spans several halls but fits within one datacentre,
the assessor can establish presence at that site. Extending the claim
to a country requires accepted references linking the boundaries.

Conversely, a valid, nonempty region entirely outside the approved
hall establishes absence at the observation time. Even a broad
geographic observation can rule out a named datacentre. Silence alone
leaves a gap in coverage.

\subsection{Evidence across the execution interval}

Suppose two rounds of measurements place G17 inside the hall.
Could it have left and returned between rounds? Even within a round,
witnesses may observe the responder at different times. The assessor
therefore places each observation on the execution timeline, allowing
for uncertainty in how the clocks align.

For each instant under review, the assessor multiplies the longest
plausible gap to each observation by a justified upper bound on the
responder's speed. Adding this distance to each bound allows for
movement. If clock uncertainty or long gaps enlarge the processor
region beyond the hall, the assessor needs further evidence, such as
monitoring that records when the server is removed from a fixed rack.

Signed hardware reports identify the enrolled processors and their
measured state. The inference software, or \emph{runtime}, signs a
progress record called a \emph{checkpoint} before and after each round.
The second checkpoint commits to the measurements. Together with the
final commitment to the output, these records link the observations to
one attempt. The timing and movement bounds determine which parts of
that attempt have location coverage.

\subsection{Trust and adversarial control}
\label{sec:trust}

The provider and operator may collude to run the inference elsewhere,
submit genuine records from G17 or withhold evidence. We assume that
the hardware isolates the approved runtime in a protected virtual
machine, or \emph{guest}. We trust the guest, including its operating
system and GPU driver, to protect the runtime's signing key and ensure
that the enrolled processors perform the work and produce the result.

Someone with physical access could detach the responder, replace G17
or move a witness. At commissioning, an independent custodian records
the survey and checks how the responder is attached to the enrolled
hardware. The relying party controls who may update these records or
configure the witnesses. The installation must prevent changes that
invalidate the evidence or detect and report them in time for the
assessor to revise the affected coverage.

Each witness measures distance and separately appraises the evidence.
We assume that witness and responder firmware protect their keys and
timing state. Under the conditions in Section~\ref{sec:agreement}, one
faulty appraisal component cannot cause honest witnesses to approve
conflicting histories. However, the location claim still requires
valid bounds from all four measurement components, even under signal
interference. Table~\ref{tab:assumption-status} summarises these
assumptions.

\begin{table}[!ht]
\centering\small
\caption{Premises for assessing the location of a workload.}
\label{tab:assumption-status}
\renewcommand{\arraystretch}{1.12}
\begin{tabular}{@{}>{\raggedright\arraybackslash}p{.28\columnwidth}
                 >{\raggedright\arraybackslash}p{.66\columnwidth}@{}}
\toprule
Premise & What the assessor needs\\ \midrule
Site survey & Fixed witness positions that refer to the approved boundary.\\
Distance and time & Conservative distance bounds placed on the execution timeline.\\
Attachment & Each enrolled processor stays within $\delta$ of its
assigned responder.\\
Continuity & Bounded movement or evidence of a fixed installation
between observations.\\
Execution & Records of the work the enrolled processors performed and the
output they produced.\\
Witness control & Independent configuration control and protected
keys and timing state.\\
\bottomrule
\end{tabular}
\end{table}

Section~\ref{sec:design} describes how the participants bind the survey
and installation references to the records produced during execution.

%% file: figures/witness-hall-and-assembly.tex
\begingroup
\def\hallHeight{6.60cm}
\def\detailHeight{6.60cm}
\begin{tikzpicture}[
  font=\sffamily\footnotesize,
  >=Stealth,
  tag/.style={fill=white,fill opacity=.92,text opacity=1,
    inner sep=2pt,rounded corners=1pt},
  leader/.style={draw=researchgrey,line width=.6pt},
  panelnote/.style={anchor=north west,inner sep=0,align=left,
    text=researchgrey,font=\sffamily\scriptsize},
]
  \useasboundingbox (0,-.20) rectangle (17.5,6.65);
  \node[anchor=south west,inner sep=0] (hall) at (0,0)
    {\includegraphics[width=11cm,height=\hallHeight]{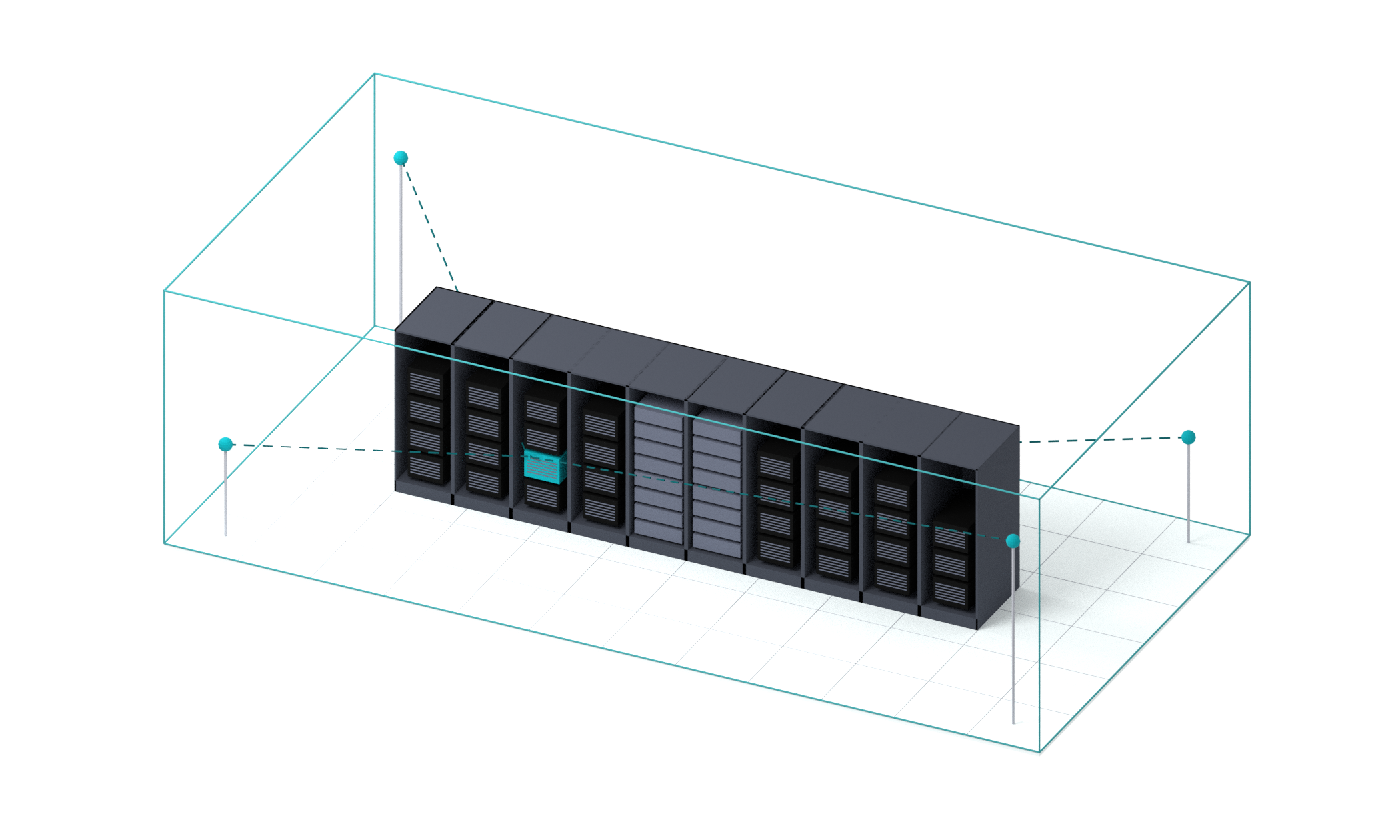}};
  \node[anchor=south west,inner sep=0] (detail) at (11.2,0)
    {\includegraphics[height=\detailHeight]{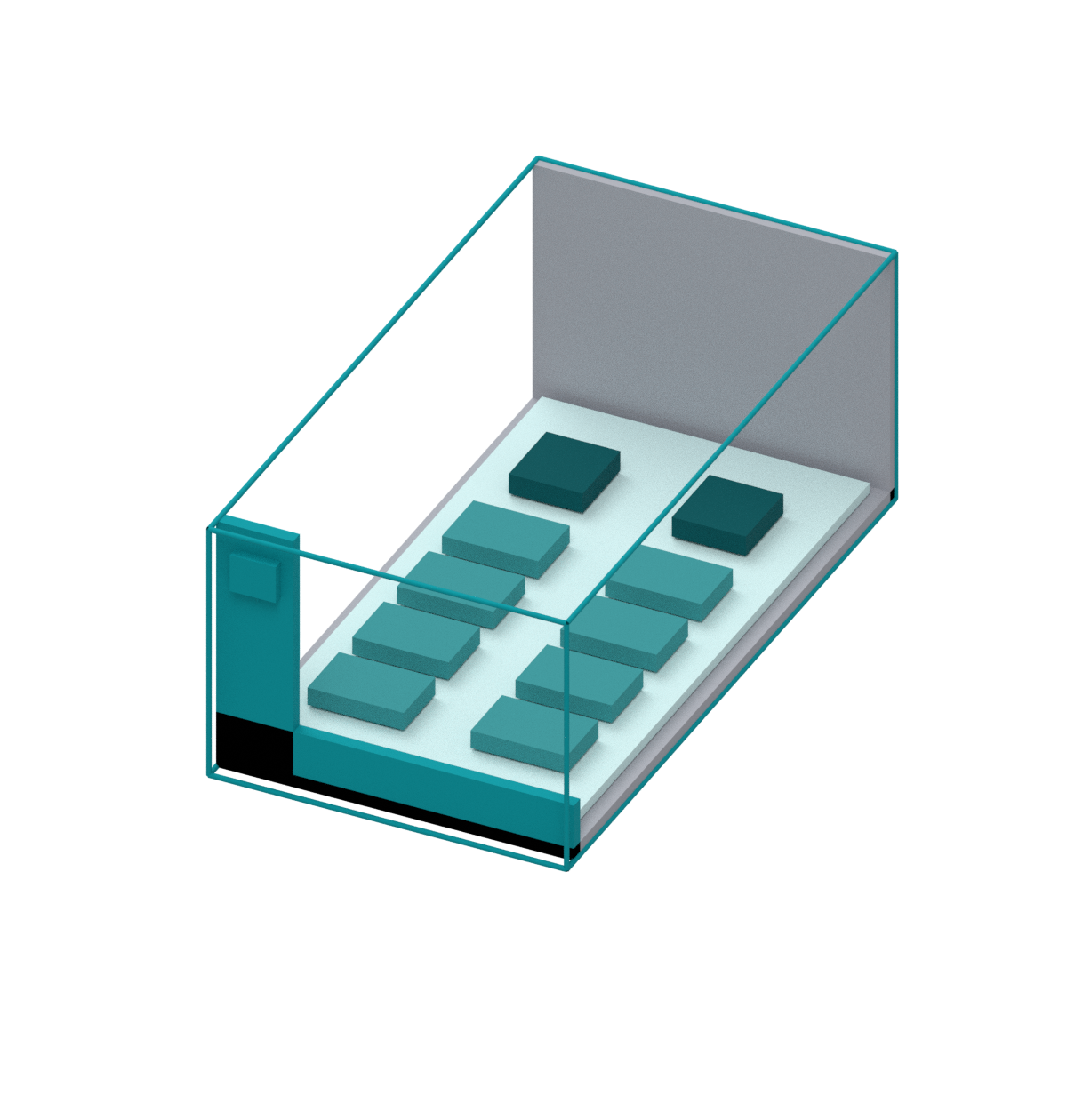}};
  \input{figures/witness-render-labels}
  \foreach \id in {W1,W3,W4} {
    \node[tag,above=3pt,text=researchtealdark,font=\sffamily\bfseries\footnotesize]
      at (hall-\id) {\id};
  }
  \node[tag,right=3pt,text=researchtealdark,font=\sffamily\bfseries\footnotesize]
    at (hall-W2) {W2};
  \node[tag,anchor=east,align=right] (assembly-label) at (2.0,1.65)
    {Assembly $A$\\Responder $S$};
  \draw[leader] (hall-S) -- (assembly-label.east);
  \node[tag,anchor=north] (hall-label) at (8.05,.40)
    {Hall boundary $Z$};
  \draw[leader] (hall-boundary) -- (hall-label.north);
  \draw[leader,<->] (hall-frontage_left) -- (hall-frontage_right)
    node[tag,midway,sloped,below=2pt,font=\sffamily\scriptsize] {8.0 m cabinet frontage};
  \node[tag,anchor=south west,align=left,text=researchtealdark]
    (responder-label) at (11.35,4.55) {Responder $S$\\Measurement and timing};
  \draw[leader] (detail-S) -- (responder-label.south west);
  \node[tag,anchor=east] (cpu-label) at (17.40,3.25) {2 CPUs};
  \draw[leader] (detail-CPU) -- (cpu-label.west);
  \node[tag,anchor=east] (gpu-label) at (17.40,1.80) {8 GPUs};
  \draw[leader] (detail-GPU) -- (gpu-label.west);
  \node[tag,anchor=south east,align=right,text=researchtealdark]
    (boundary-label) at (17.40,6.05)
    {Intended protection\\boundary};
  \draw[leader] (detail-boundary) -- (boundary-label.south);
\end{tikzpicture}
\endgroup

%% file: manuscript/design.tex
A genuine location record for GPU~G17 could accompany a result produced
elsewhere. To check which processors performed the work and where
they were, we link each set of physical measurements to signed
runtime checkpoints and fresh CPU and GPU reports. The witnesses
determine which parts of the run the evidence covers, so an independent
assessor can later check the full history against the claim in
Section~\ref{sec:claim}.

\begin{figure*}[!t]
 \centering
 \includegraphics[width=.94\textwidth]{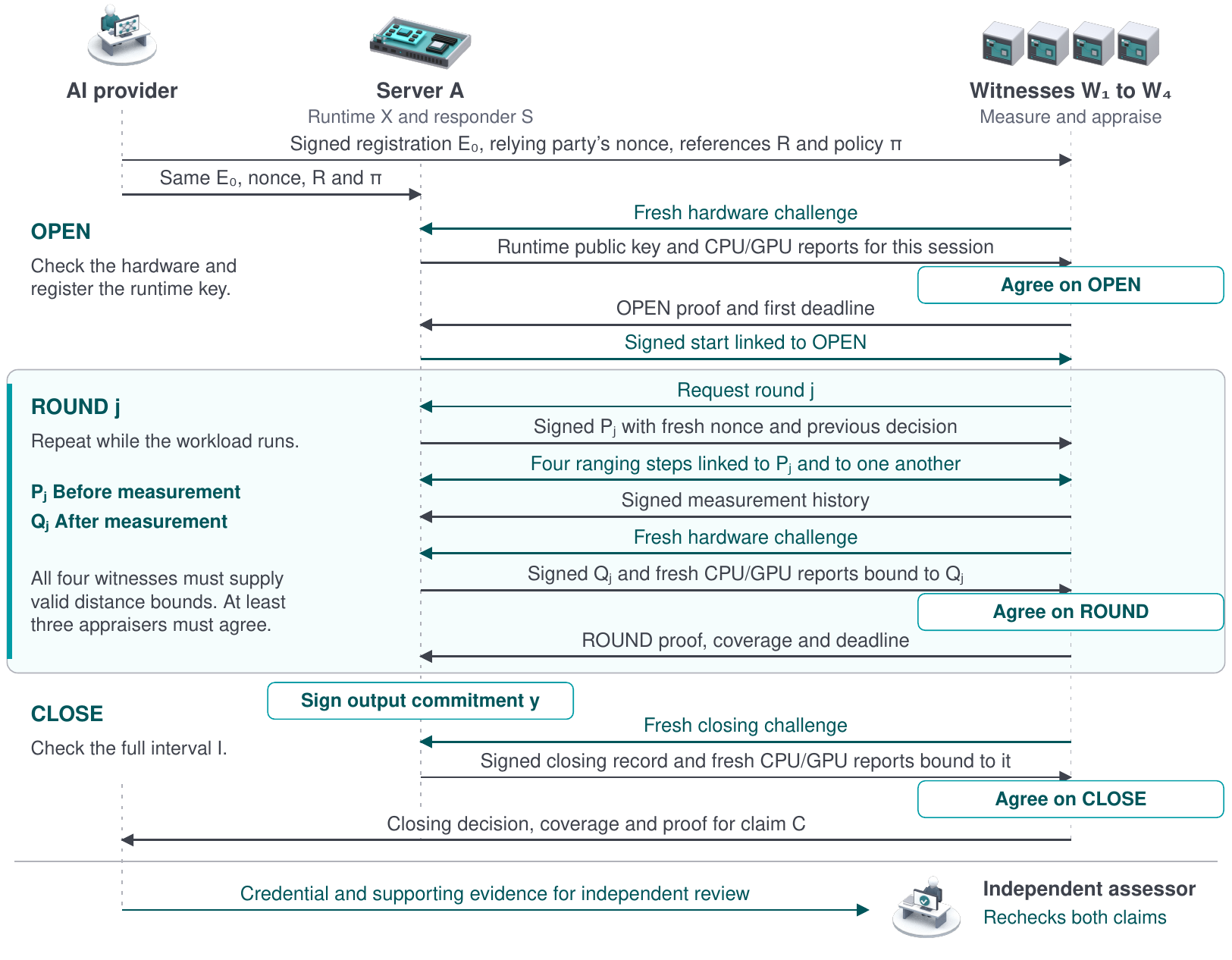}
 \caption{One execution with repeated measurement rounds. Checkpoints
 $P_j$ and $Q_j$ bracket the four witness measurements. After a
 supported closing decision, the provider passes the credential and
 supporting records to the independent assessor.}
 \label{fig:protocol}
\end{figure*}

Figure~\ref{fig:protocol} follows one registered attempt through a
\emph{session}. The witnesses open the session, renew the evidence
in successive measurement rounds and close it once the result is
available. Several requests can share a session if each has its own
execution records and the assessor checks coverage for each request
separately (Appendix~\ref{app:request-verification}).

\subsection{Commissioning the witnessing zone}

Before the first session, the custodian records the approved region
and each witness's surveyed position alongside its identity and keys.
The commissioning record links responder~$S$ to the enrolled processors.
For each processor, the allowance $\delta$ must cover the distance from
the responder's measurement point to the farthest point of the
processor package. Operating rules specify how to report detachment
and when to repeat commissioning.

Each witness $W_i=(M_i,V_i)$ holds separate keys for its measurement
component $M_i$ and its appraiser $V_i$. A setup authority
authenticates device boot identities and approves peer keys for
ranging. The witnesses follow an agreed measurement order. We assume
they can supply a fresh challenge for each set of hardware reports.
Only the appraisers vote on decisions.

\subsection{Establishing an attested execution session}
\label{sec:opening}

The relying party selects the accepted references $R$, including the
commissioning record, and the appraisal policy $\pi$, which sets the
evidence requirements and time limits. It supplies a fresh value, or
nonce, to distinguish this attempt from earlier ones. The AI provider
sends both the server and the witnesses the same signed registration
of $E_0$ together with the nonce, $R$ and $\pi$.

The approved runtime $X$ checks the program and model configuration
against $E_0$ and $\pi$ and verifies the declared inputs. It creates
an instance identifier and a signing key pair, keeping the private
key inside the guest. The session identifier $\mathsf{sid}$ binds
the instance and its public key $k_X$ to the registered attempt and
enrolled hardware, including $S$. It commits to $Z$, $R$ and $\pi$
and incorporates the relying party's nonce.

The witnesses challenge $X$ to obtain a fresh GPU report bound to
$\mathsf{sid}$. The CPU report commits to the GPU evidence and
$k_X$, so the witnesses can
check which runtime key belongs to this session. Once they accept the
reports, the witnesses issue an \texttt{OPEN} decision with a deadline
for the first measurement round. After verifying the decision proof,
$X$ signs the start record and checks the GPU identity before dispatch.
The first round must still establish location coverage back to that start.

\subsection{Binding physical observations to execution}
\label{sec:round}

When the witnesses request measurement round $j$, $X$ checks that
the previous decision authorises it. For the first round, that
decision is \texttt{OPEN}.

\begin{enumerate}
 \setlength{\itemsep}{.2em}
 \item $X$ signs a checkpoint $P_j$ recording progress and local time.
 It binds a fresh nonce to the session and round, linking them to
 the signed start and previous decision.
 \item The four witnesses measure their distances to $S$ in the
 registered order. Each exchange commits to $P_j$ and the preceding
 receipt. The witness and responder authenticate each other's device
 and boot identities, then derive a fresh key for the scrambled
 timestamp sequence (STS) used in the timed exchange. Both sign
 records of the exchange.
 \item $X$ signs a second checkpoint $Q_j$ linking $P_j$ to the
 measurement history and updated progress. It combines a fresh
 challenge from the witnesses with the digest of $Q_j$ and the session and
 round identifiers to request a GPU report. The CPU report commits
 to a signed runtime record containing the GPU evidence digest.
 \item Each $V_i$ checks the linked records against $R$ and $\pi$.
 The witnesses agree on a \texttt{ROUND} decision recording the
 finding and coverage. A supported decision also sets a renewal
 deadline.
\end{enumerate}

The checkpoints thus tie the measurements to one attempt
(Appendix~\ref{app:records}). Additional progress records require
no fresh hardware reports, but their location coverage still depends
on the timing of the measurements.

\subsection{Establishing location coverage over time}
\label{sec:coverage}

Each witness $W_i$ at surveyed position $p_i$ supplies an upper bound
$b_i$ on its distance to the responder, allowing for survey and timing
errors (Appendix~\ref{app:ranging-theory}). Appraisers map each
observation to an interval $T_i$ on the execution timeline to account
for clock uncertainty
(Appendix~\ref{app:reference-time}).

To appraise a candidate time interval, or cell, $L$, we allow for motion
between the observations and every time in that cell. With accepted
responder speed bound $v_{\max}$, define
\begin{equation}
\begin{aligned}
 \beta_i(L)&=b_i+v_{\max}
       \max_{t\in L,\theta\in T_i}|t-\theta|,\\
 \mathcal R_L&=\bigcap_{i\in J_L}B(p_i,\beta_i(L)).
\end{aligned}
\label{eq:region}
\end{equation}
Here $B(p,r)$ is a closed three-dimensional ball. In our profile,
$J_L$ selects one bound per witness for the same responder and round.
Using the longest possible time gap for each bound ensures that
$\mathcal R_L$ encloses the responder throughout~$L$.

The same containment test illustrated in
Figure~\ref{fig:geometry-projections} now applies over the cell. Let
$\mathcal P_L=\mathcal R_L\oplus B(0,\delta)$ denote the processor enclosure,
obtained by expanding the responder region by the attachment allowance
in every direction. For the cell to support containment, we require
\begin{equation}
 \mathcal R_L\ne\varnothing,\qquad \mathcal P_L\subseteq Z.
\label{eq:containment}
\end{equation}
For a supported completed claim, accepted cells must cover all of $I$.
The assessor can certify containment using a weighted enclosing sphere
(Appendix~\ref{app:geometry-short}). A sphere that crosses the boundary
can leave the finding inconclusive even when a tighter enclosure fits.

\subsection{Witness agreement, renewal and closure}
\label{sec:agreement}

Clock mappings place measurements on the execution timeline. Since
each renewal relies on the preceding decision, the witnesses must
also agree on a single history. We require Byzantine fault-tolerant
agreement with deterministic finality, so that once the appraisers
finalise a decision, a conflicting one cannot replace it.

In our four-witness design, at least three appraisers must sign the
same decision. Any two such quorums share at least two members, so
at least one is honest if at most one appraiser is faulty. Safety
across voting rounds also requires honest appraisers to follow the
protocol's locking rules and preserve their voting state through
recovery~\cite{comet2026consensus}. The location check still requires
valid distance bounds from all four witnesses.

Each supported \texttt{ROUND} records the interval covered so far
and grants a single-use permit to renew or close. It expires when a
report or observation reaches its age limit, or sooner if movement
could exhaust the clearance to the boundary. Coverage up to that
deadline still requires a further check.

Before accepting a renewal, $X$ verifies the decision proof and its
link to the preceding decision. It checks that the latest plausible
current time falls within both the existing and new permits. Expiry
or an unsupported decision ends renewal. The workload may continue,
but a new session cannot fill the resulting gap in coverage.

Once the completion rule is met and pending GPU work has finished,
$X$ signs a closing record linking the output commitment $y$ to the
last decision. The witnesses then issue a fresh challenge. They check
the hardware reports bound to this record and verify that the final
permit and measurements cover completion.
If continuity relies on monitoring, they allow time for detection
and reporting (Appendix~\ref{app:reference-time}).

A supported \texttt{CLOSE} requires coverage of all of $I$. The
provider passes the credential for $C$ and its evidence to the
assessor, who verifies the decisions and recomputes coverage using
$R$ and $\pi$.

\subsection{Security of the evidence links}
\label{sec:link-security}

Returning to G17, suppose the responder stays in hall~$Z$ while the
operator moves the GPU. The responder can still verify the setup
authority's signed commands and produce genuine receipts. Applying
its location to G17 therefore requires independent assurance that
their separation stayed within $\delta$ throughout execution.

Even if G17 stays in the hall, another accelerator could produce the
result. At commissioning, the custodian must link the device identifier
used by the guest to the physical GPU identified in the attestation
report. The guest must check that identifier before dispatch and
keep the work on that GPU through completion.
If the policy also requires the GPU to authenticate the measured
guest, the assessor needs evidence binding the guest's identity to
the credential it used to establish the channel.

These physical and execution assumptions determine what an assessor
can infer from a supported decision.

%% file: manuscript/security.tex
The witnesses observe the responder at discrete times. When do these
observations establish that the processors responsible for the result
stayed inside $Z$ throughout execution? Our objective is to rule out
\emph{false support}, where the assessor accepts $C$ even though
$\mathsf{True}(C,\tau)$ fails in the actual execution.

\subsection{Support for the completed claim}

Each observation constrains the responder's position at the time of
measurement. A bound on its speed extends that constraint to nearby
times, while the attachment bound extends it to the processors.

\begin{lemma}[Conditional support for a completed execution]
\label{lem:claim-support}
Suppose the authenticated closing record binds $y$ to the result
of attempt $E_0$. Assume the trusted runtime ensures that $\mathcal H$
performs all registered operations on the declared input and checks
completion before releasing the result. Assume valid site references
and physical bounds as in Section~\ref{sec:trust}, with valid clock
mappings placing execution within $I$. If accepted cells cover $I$ and
each satisfies Equation~\eqref{eq:containment}, then
$\mathsf{True}(C,\tau)$ holds.
\end{lemma}
\begin{proof}
The execution and timing premises give
$\mathsf{Exec}_{\tau}(E,\mathcal H,I)$, the first condition in
Equation~\eqref{eq:claim-truth}.

For any $t\in I$, let $L$ be an accepted cell that contains $t$, and let
$s(t)$ denote the responder's actual position at that time. For each
observation $i\in J_L$, the clock mapping places the observation at
some $\theta_i\in T_i$. The distance bound at $\theta_i$ and the motion
bound give
\[
 \|s(t)-p_i\|
 \leq b_i+v_{\max}|t-\theta_i|
 \leq \beta_i(L)
\]
by the triangle inequality. Hence $s(t)\in\mathcal R_L$. The
attachment bound places each participating processor within $\delta$ of
$s(t)$ and thus inside $\mathcal P_L$. Equation~\eqref{eq:containment}
places that enclosure in $Z$. Since this holds for every $t\in I$, the
residence condition also holds.
\end{proof}

A gap between observations can therefore have continuous coverage
if the processor enclosure stays inside $Z$ for every intervening cell.

\subsection{Appraisal failures and findings}

The assessor rejects records from another attempt or an inconsistent
decision history. If the remaining evidence leaves a gap in coverage
or admits positions on both sides of the boundary, the finding may
be \emph{inconclusive}. A late integrity report can withdraw coverage from
the earliest time a change could have affected the installation
(Appendix~\ref{app:reference-time}).

A \emph{contradiction} requires evidence incompatible with the claim.
For example, if a valid, nonempty enclosure satisfies
$\mathcal P_L\cap Z=\varnothing$ for any nonempty cell $L\subseteq I$,
the processors were outside $Z$ throughout that cell. Similarly, a trustworthy
record of premature termination contradicts successful completion.

False support can arise even when all appraisers agree. A single
underestimated distance bound can exclude the true position and leave
an enclosure wholly inside $Z$ while the equipment is outside.
We therefore consider a \emph{relaxed intersection}~\cite{desrochers2015set}.

\begin{corollary}[One faulty distance bound]
\label{cor:one-fault}
Allow at most one invalid bound per cell, retaining the other assumptions
of Lemma~\ref{lem:claim-support}. Let $\mathcal P_{L,-k}$ be the
processor enclosure after omitting witness $k$. If the union
$\mathcal P_L^{(1)}=\bigcup_{k\in J_L}\mathcal P_{L,-k}$ is nonempty
and lies within $Z$ for every cell in a cover of $I$, then
$\mathsf{True}(C,\tau)$ holds.
\end{corollary}
\begin{proof}
At least one triple per cell has only valid bounds. Its enclosure
contains the processors throughout the cell, so the union does too.
\end{proof}

This check uses all four measurements regardless of which appraisers voted.

The policy boundary can thus guide witness placement. For a hall-level
claim, the geometry need only rule out every processor position outside
the hall under the assumed fault model. The exact coordinates may
remain ambiguous.

%% file: manuscript/evaluation.tex
Can an assessor verify where a particular inference ran when many
requests finish between location measurements? Our preliminary
evaluation examines how much of a run the observations cover and
how quickly the prototype can renew the evidence during inference.

\subsection{Laboratory installation}
\label{sec:prototype}

\begin{figure}[!t]
 \centering
 \includegraphics[width=\columnwidth]{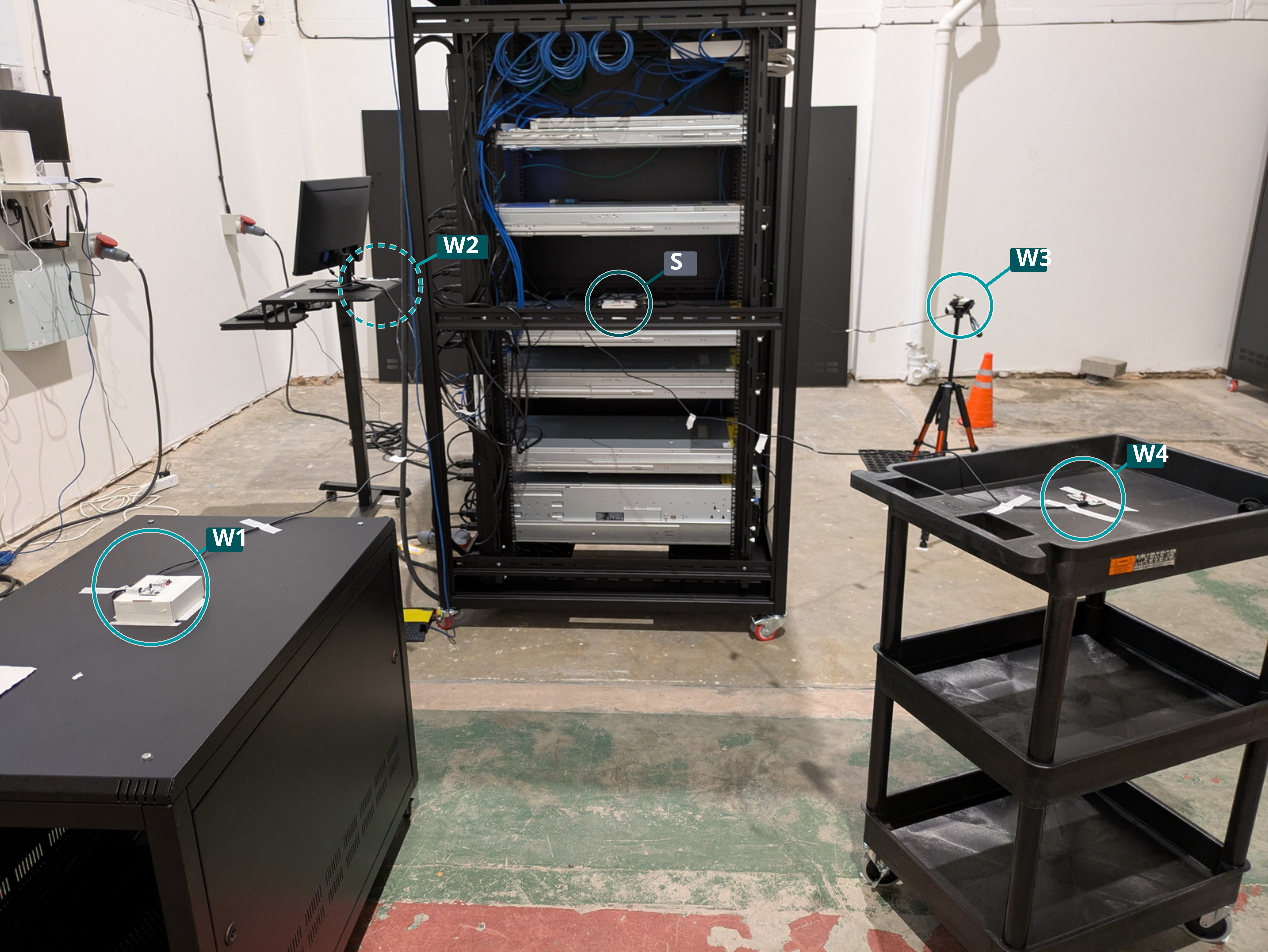}
 \caption{Server-mounted responder $S$ and four witness boards.
 The correspondence between physical
 witness labels and device identifiers in the logs is provisional.}
 \label{fig:installation}
\end{figure}

\begin{figure*}[!t]
 \centering
 \includegraphics[width=\textwidth]{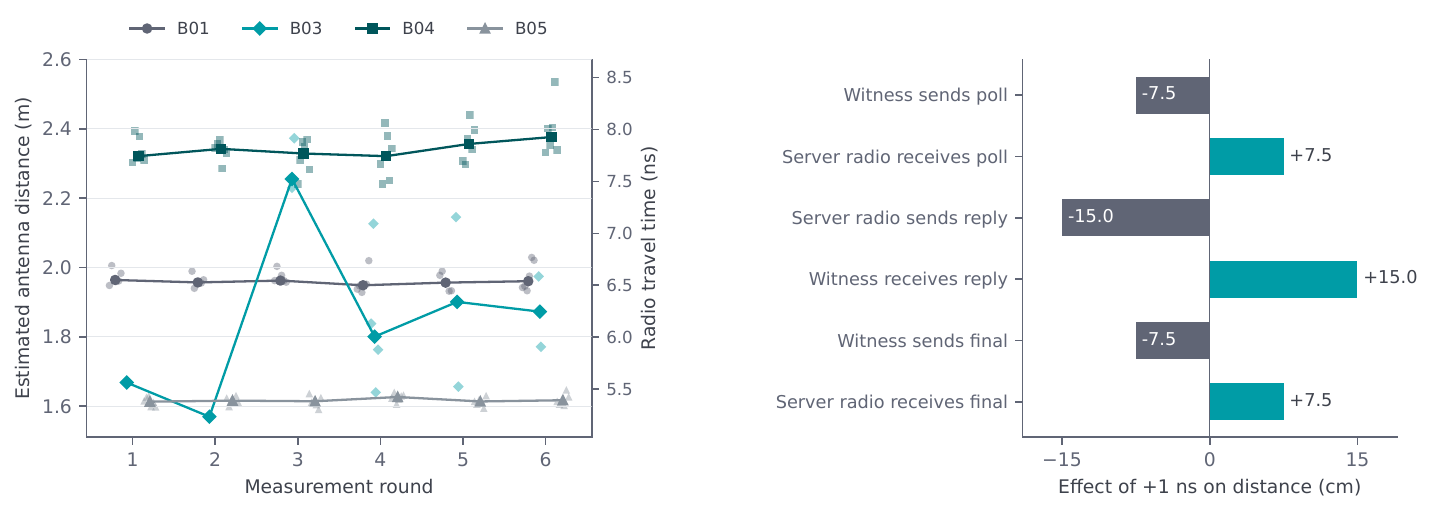}
 \caption{Estimating distance from one-way signal travel time. Left,
 each point represents one exchange and lines join the round medians
 for each link. Right, the effect of shifting one timestamp in an
 example exchange by 1\,ns.}
 \label{fig:radio-nanoseconds}
\end{figure*}

The server-mounted responder and four witnesses in
Figure~\ref{fig:installation} use DWM3001CDK boards to timestamp
ultra-wideband (UWB) exchanges in hardware and sign captures and
receipts~\cite{qorvoDwm3001Cdk}. The firmware authenticates ranging
on channel~9 with 128-symbol scrambled timestamp sequences (STS)
and applies a receiver check adapted from Aad et al.'s
artifact~\cite{aad2026fast,aadFastArtifact}.

The inference worker runs in a measured SEV-SNP guest on an AMD
EPYC 9335 CPU with an NVIDIA H200 NVL GPU. In confidential mode,
the GPU establishes a Security Protocol and Data Model (SPDM)
session with the guest driver and protects transfers over
PCIe~\cite{nvidia-hopper-cc}.

The worker checks the CUDA device UUID before launch. The assessor
checks the GPU report and recorded offload on replay. We assume
the UUID and report identify the same GPU and the guest maintains
that assignment. Verifying that the GPU authenticated this guest
also requires linking the requester credential to the guest's
measured identity~\cite{nvidia-open-driver-595}
(Section~\ref{sec:link-security}).

To model a task an incident-response agent might perform, we keep a
quantised Qwen3-4B model loaded on the GPU and alternate between two
synthetic credential alerts~\cite{qwen2025gguf,llamacpp2026pinned}.
Each request asks the model to classify the activity and cite relevant
records. The runtime signs progress during inference and at request
boundaries.

The laboratory controller scheduled exchanges and supplied fresh
challenges and reference times (Appendix~\ref{app:reference-time}).
An accepted authority checked the raw hardware and radio records.
Four equally weighted appraisers under shared administration used
its signed receipts to assess coverage. We used CometBFT~\cite{comet2026consensus}
for agreement (Section~\ref{sec:agreement}). A commit required at
least three appraisers to sign precommits for the same block at the
same height and voting round.

We define the approved region as a test cube 8\,m on each side.
We fit witness positions to tape measurements and allow 250\,mm for
position uncertainty (Appendix~\ref{app:experimental-parameters}).
Our baseline assumes a fixed installation with each processor held
within 100\,mm of the responder. For the radio clocks we assume a
40\,ppm oscillator tolerance and up to 100\,ppb rate variation during
an exchange. We allow 1\,ns of error per measured interval.

\subsection{Location and time coverage}
\label{sec:spatial-results}

\begin{figure*}[!t]
 \centering
 \includegraphics[width=\textwidth]{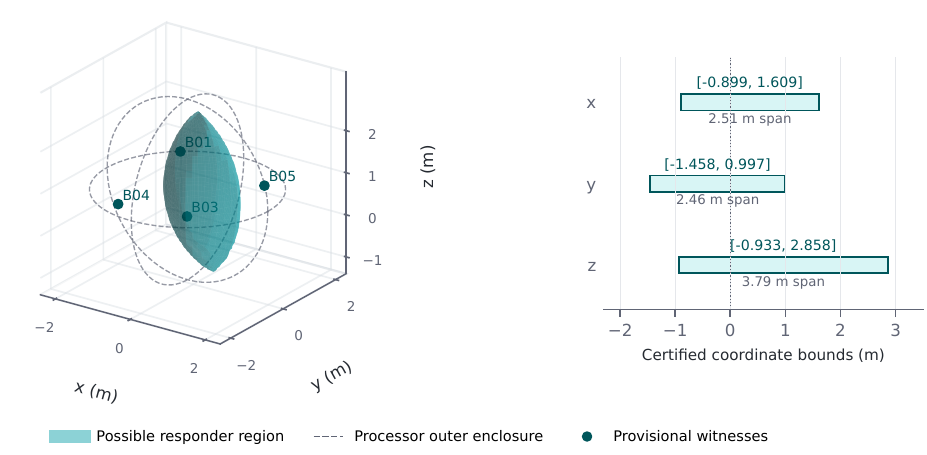}
 \caption{Second round of measurements. The dashed sphere encloses
 possible processor positions, allowing for the maximum separation
 from the responder. The dots mark the assumed witness positions.
 The bars show separately certified bounds along each axis.}
 \label{fig:spatial-result}
\end{figure*}

\begin{figure*}[!t]
 \centering
 \includegraphics[width=\textwidth]{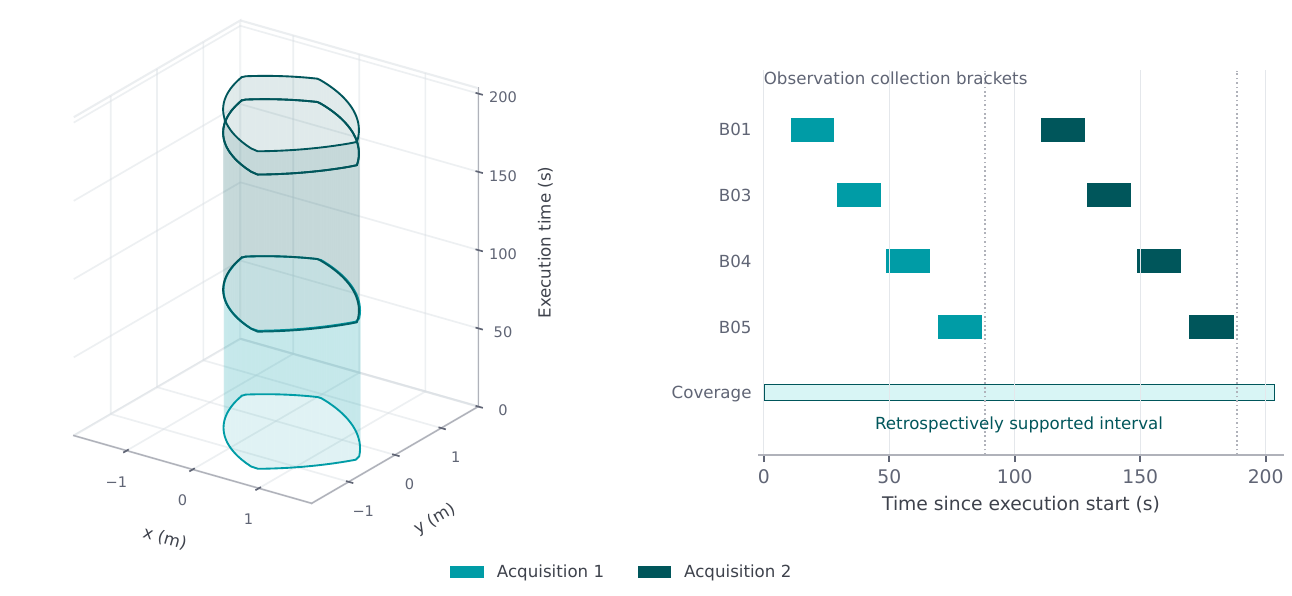}
 \caption{Coverage of the 434-request session. Left, possible responder
 positions projected onto the floor plan, with elapsed time on the
 vertical axis. Right, the witnesses' measurement windows and the
 coverage inferred between them assuming the installation stayed fixed.}
 \label{fig:spacetime-result}
\end{figure*}

\begin{figure*}[!t]
 \centering
 \includegraphics[width=\textwidth]{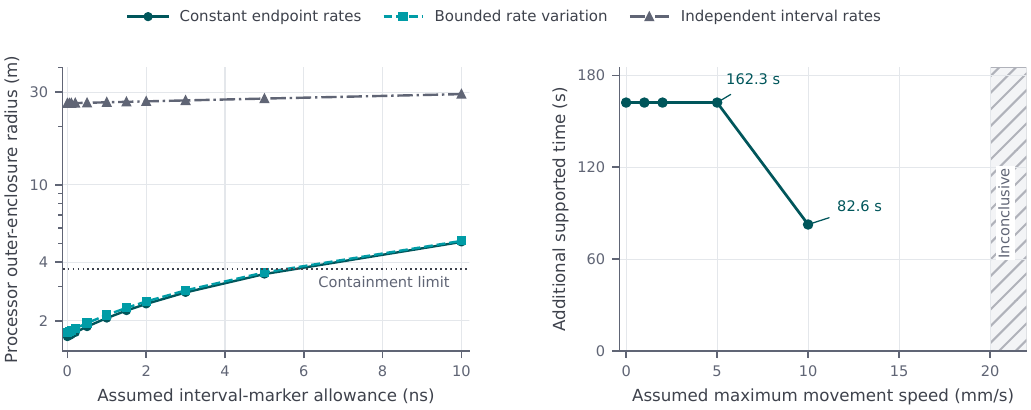}
 \caption{Reappraising the second round with equal certificate
 weights. Left, the effect of clock assumptions on the enclosing
 sphere. The dotted line marks the largest radius that fits the cube.
 Right, how long the observations could still support containment
 after the round at each assumed speed limit.}
 \label{fig:assumption-sensitivity}
\end{figure*}

\paragraph{Estimating distance.}
The three radio messages span 4\,ms, mostly spent waiting for
replies. We use six transmission and reception timestamps to account
for those delays. In one exchange the estimated one-way travel time
is 6.50\,ns, corresponding to 1.95\,m.

Across 121 exchanges in six rounds, estimates vary most on link B03
(Figure~\ref{fig:radio-nanoseconds}, left). Shifting one timestamp
in the example by 1\,ns changes the estimate by about 7.5 or 15\,cm
(right). The upper bounds account for this timing uncertainty
(Appendix~\ref{app:ranging-theory}).

\paragraph{Checking containment over a completed run.}
In a separate experiment, our primary inference session lasted
203.43\,s and included 434 requests. Both measurement rounds placed the processor enclosure
inside the test cube after accounting for attachment. With equal
weights, the second round gives an enclosing sphere of radius 2.145\,m
(Figure~\ref{fig:spatial-result}). Appendix~\ref{app:witness-contribution}
examines each witness's contribution.

Under the fixed-installation assumption, the first round supports
containment back to the signed start. At closure the assessor uses
the second round to extend coverage through completion
(Figure~\ref{fig:spacetime-result}).

\paragraph{Clock stability.}
Figure~\ref{fig:assumption-sensitivity} (left) shows how the clock
model affects the same measurements. If the rate can vary
independently for each interval
within $\pm40$\,ppm of nominal, the second round's enclosure radius
grows from 2.145 to 26.585\,m at the same 1\,ns allowance. A position
outside the cube then satisfies all four bounds, leaving containment
unresolved.

In separate radio diagnostics, the estimated rate difference between
the two radios changed by up to 253\,ppb within an exchange. We use
that value in place of the 100\,ppb variation allowance and reappraise
both measurement rounds. The processor enclosures grow to about
2.26\,m in radius and both still fit inside the test cube.

\paragraph{Movement between observations.}
In Figure~\ref{fig:assumption-sensitivity} (right), \emph{additional
supported time} is how long the same observations could support
containment beyond the second round. With the server fixed,
162.3\,s remain before the oldest observation reaches the policy's
240\,s age limit. Allowing movement at up to 10\,mm/s reduces that
time to 82.6\,s. At 20\,mm/s the equal-weight certificate leaves
the round inconclusive. Other weights can establish containment for that
round (Appendix~\ref{app:geometry-short}). Appendix~\ref{app:joint-sensitivity}
examines both assumptions together and illustrates how a responder
could leave the cube and return between measurement windows.

\paragraph{One faulty distance bound.}
At each of 24 hypothetical positions outside the cube,
we shorten one witness's bound at a time, keeping the other three
valid. Assigning all certificate weight to the faulty bound
(Appendix~\ref{app:geometry-short}) yields false support in all
96 constructed cases. We then apply Corollary~\ref{cor:one-fault}
offline with equal weights within each triple. This check withholds
support in all 96 cases and still supports both measured rounds.

\begin{figure*}[!t]
 \centering
 \includegraphics[width=.93\textwidth]{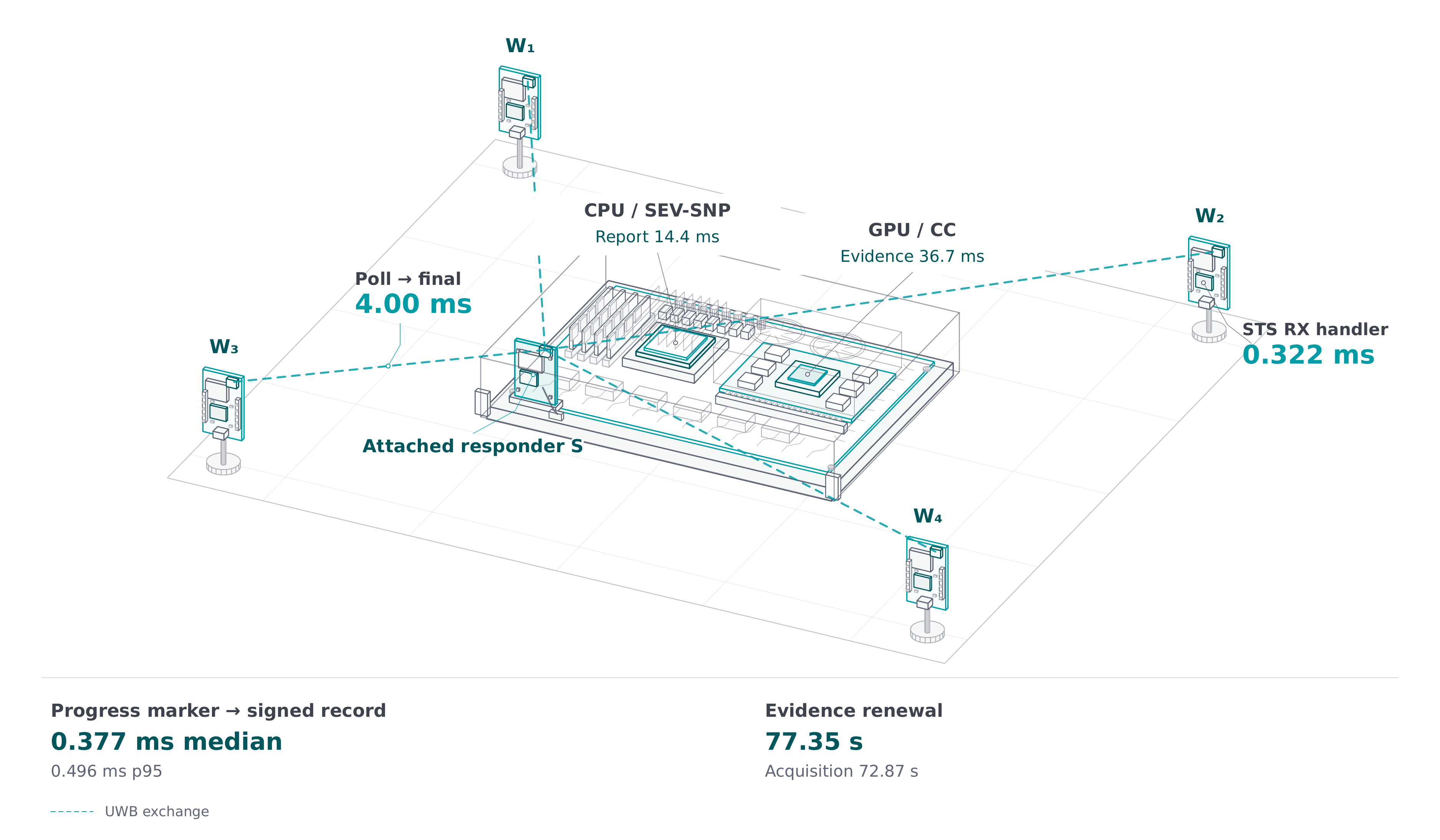}
 \caption{Checkpoint timing in the 434-request session and median
 hardware and renewal timings from two renewals in a separate run.
 The receive handler timing comes from board diagnostics.}
 \label{fig:latency-blueprint}
\end{figure*}

\begin{figure*}[!t]
 \centering
 \includegraphics[width=\textwidth]{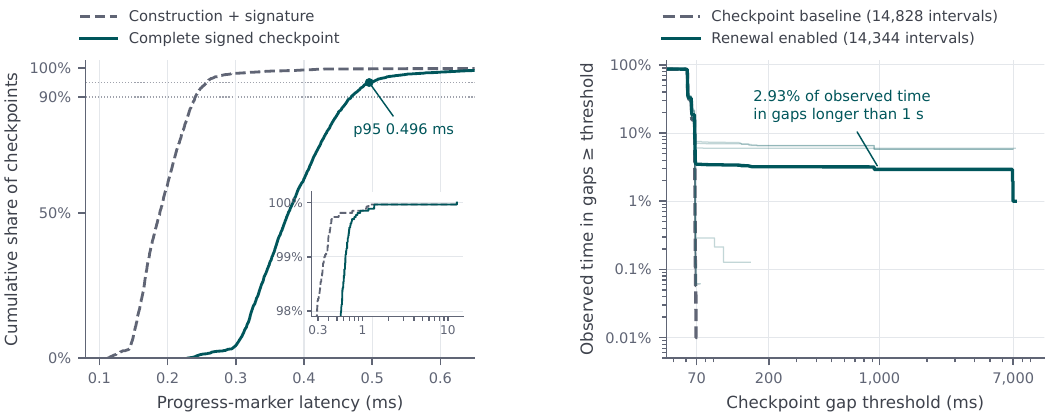}
 \caption{Left, time to sign a checkpoint and total time from progress
 to a signed record in the 434-request session. Right, the share of
 time spent in gaps between signed records at least as long as the
 threshold. Thin curves show individual windows and thick curves
 average six windows per condition.}
 \label{fig:evidence-timing}
\end{figure*}

\subsection{Evidence for completed requests}
\label{sec:binding-results}

We replay the primary session and two others with 330 and 229
requests. Each request shares the session's location evidence.
We check its input and output commitments and verify that its
entire execution interval falls within the session's coverage
(Appendix~\ref{app:request-verification}). All 993 requests pass.

We next test whether evidence can be reused out of context. The
protocol rejects all fourteen invalid submissions on replay, including
a GPU report from a different renewal. Both valid controls pass.
A separate check rejects an output from another request.

In live tests the prototype rejects records from another run. We
also submit a result computed on the same host's CPU after the
enrolled GPU worker stops. The witnesses find that the worker
terminated prematurely, contradicting the claim of successful
completion.

We then add synthetic monitoring reports to the 434-request session.
A late report withdraws coverage from the earliest possible time of
a change, leaving one request inconclusive. In a separate recovery
scenario, 59 requests overlap the gap before the installation is
accepted again. The remaining requests retain support in both cases.
When the monitoring record is incomplete, the entire session remains
inconclusive.

\subsection{Evidence renewal during inference}
\label{sec:latency-results}

The runtime can sign progress records while the witnesses collect
fresh evidence for the next coverage decision.
Figure~\ref{fig:latency-blueprint} shows how long each operation takes.

\paragraph{Time to renew location evidence.}
In a separate timing session, we measured two consecutive renewals.
Each took about 77\,s from the start of a round until the runtime
accepted the witnesses' decision (Table~\ref{tab:renewal-breakdown}).
Although one radio exchange spans only 4\,ms, the prototype sets up
each link in turn, collects multiple exchanges and obtains signed
records. Together these steps took about 73\,s per renewal (94\%).
Pair setup and chained receipts alone accounted for about 41\,s
(Table~\ref{tab:acquisition-breakdown}).

\input{data/evaluation-renewal}

The guest obtained the CPU and GPU reports locally in milliseconds
(Figure~\ref{fig:latency-blueprint}). Checking those reports took
3.53\,s per renewal.

\paragraph{Time to produce progress evidence.}
For 2,604 intermediate checkpoints in the primary session, the time
from a progress marker to a signed record had a median of 0.377\,ms
and a 95th percentile of 0.496\,ms (Figure~\ref{fig:evidence-timing},
left). Across all 3,906 records, including request boundaries, the
median gap was 61\,ms and the median request lasted about half a
second (Table~\ref{tab:checkpoint-summary}).

\input{data/evaluation-checkpoint-summary}

\paragraph{Progress during renewal.}
To see whether progress records still arrived regularly during
renewal, we compared six pairs of 120-second windows. Both windows
in each pair used the same checkpoint settings and one included a
renewal. In three renewal windows we observed gaps of about seven
seconds between signed records. Gaps longer than one second accounted
for an average of 2.93\% of observed time in renewal windows and
zero in the others (Figure~\ref{fig:evidence-timing}, right).
These gaps concern the timing of progress records. All six renewal
runs retained location support on replay.

In a longer run, the runtime completed 1,157 requests, but its permit
expired during delivery of the records. The session ended without
a credential (Appendix~\ref{app:repeated-renewal}).

\subsection{Discussion}

These results provide preliminary evidence that periodic physical
observations can support independent verification of where individual
inference requests ran. Under the laboratory assumptions, two rounds
of measurements sufficed to check all 434 requests in the primary
session. Signed execution records linked each request to the enrolled
processors, so requests could share location evidence whenever it
covered their full execution intervals. When simulated monitoring
reports revealed a gap in coverage, the assessor could identify
the affected requests.

In our test cube, changing the clock assumptions alone could make
containment inconclusive. Even when the measurements supported
containment, allowing for more movement shortened the time available
to renew the evidence. In our prototype, link setup and receipt
handling accounted for over half the renewal delay. Continuous
location assurance during a live run therefore depends on whether
the system can complete each renewal before the existing evidence
ceases to support the location claim.

%% file: data/evaluation-renewal.tex
\begin{table}[!ht]
\centering\small
\caption{Time spent at each stage of two evidence renewals in one
session, in seconds. Stages sum to each total before rounding.}
\label{tab:renewal-breakdown}
\renewcommand{\arraystretch}{1.12}
\setlength{\tabcolsep}{4pt}
\begin{tabular}{@{}lrr@{}}
\toprule
Stage & Renewal 1 & Renewal 2\\ \midrule
Collect four witnesses' records & 72.879 & 72.859\\
Check CPU/GPU evidence & 3.529 & 3.530\\
Agreement and proof check & 0.719 & 0.802\\
Other processing and delivery & 0.190 & 0.190\\
\midrule
Complete renewal & 77.317 & 77.380\\
\bottomrule
\end{tabular}
\end{table}

%% file: data/evaluation-checkpoint-summary.tex
\begin{table}[!ht]
\centering\small
\caption{Progress and request timings in the primary session, in
milliseconds. Each row summarises its own set of measured intervals.}
\label{tab:checkpoint-summary}
\renewcommand{\arraystretch}{1.12}
\setlength{\tabcolsep}{3pt}
\begin{tabular}{@{}lrrrr@{}}
\toprule
Interval & Median & p90 & p95 & Max.\\ \midrule
Progress to signed record & 0.377 & 0.469 & 0.496 & 12.746\\
Between signed records & 61.307 & 68.128 & 68.277 & 7,084.096\\
Request duration & 507.661 & 512.541 & 514.701 & 7,376.210\\
\bottomrule
\end{tabular}
\end{table}

%% file: manuscript/related-work.tex
Establishing where a workload ran draws on several areas of research.
We examine how existing approaches link computations to physical
hardware and establish its location over time. We also consider the
trust placed in the infrastructure that produces the evidence.

\paragraph{Binding attestation to a physical platform.}
Dhar et al.'s ProximiTEE connects an SGX enclave to an attached
trusted device through repeated proximity checks~\cite{dhar2020proximitee}.
Ozga et al.'s Synergia combines SGX and
TPM evidence with a trusted datacentre beacon to associate an
assessment with a site~\cite{ozga2022synergia}. More recently,
Rezabek et al.'s Data Center Execution Assurance binds a confidential
VM and platform evidence to the same chassis. The infrastructure
provider endorses the platform, so the resulting site assurance
depends on how the provider records and manages its
equipment~\cite{rezabek2026dcea,rezabek2026proofcloud}.

\paragraph{Witnesses and distance bounds.}
\v{C}apkun and Hubaux combine distance bounds with verifier geometry
for secure positioning~\cite{capkun2006secure}. Brito et al. organise
spatial constraints and collective attestation through witnessing
zones, and Tomson et al. evaluate the arrangement with physical
radios and a shared record of
observations~\cite{brito2025decentralized,tomson2026practicalpol}.
Applying this approach to inference requires accounting for the
separation between responder and processors as well as possible
movement between observations.

Leu et al.'s Ghost Peak and Anliker et al.'s study of transceiver
clocks show why a valid radio exchange can still give an unsafe
distance estimate~\cite{leu2022ghostpeak,anliker2023time}. Coppola et
al.'s PURE hardens UWB ranging for contactless payments, and Aad et
al.'s FAST characterises receiver behaviour under random-guess
distance reduction~\cite{coppola2024pure,aad2026fast}. Our prototype
adapts a receiver-side check from FAST for authenticated UWB exchanges.

\paragraph{Location credentials and workload evidence.}
The RATS architecture specifies how a verifier appraises evidence
against accepted references for a relying party~\cite{rfc9334}.
Krishnan et al.'s November 2026 V-PEA working-group draft binds
platform integrity evidence to claims from location sources and
leaves the link to individual workloads to complementary
work~\cite{krishnan2026vpea01}. The Sovereignty Certificates draft uses
signed responses from reference servers to bound platform location
and provides for periodic renewal~\cite{scwg2025sovereignty}.
Serial Alice reports combining Intel TDX and NVIDIA H100 attestation
with timed exchanges to bound both the distance to a reference server
and CPU--GPU separation~\cite{vicente2026serialalice}.

Composite CPU/GPU attestation supplies evidence about the participating
devices~\cite{intel2026composite}. SAGE studies software-based GPU
execution attestation, while WarpGuard addresses CPU/GPU control flow
on an embedded platform~\cite{ivanov2023sage,lindenmeier2026warpguard}.

Our contribution is to establish when discrete observations suffice
to verify that the processors stayed in the approved region throughout
the computation that produced a particular result. Given a trusted
execution path and a verified physical attachment, we link each
request's execution record to observations from surveyed witnesses
and check containment even between measurements.

\paragraph{Governance of verification infrastructure.}
Harack et al. examine how parties to an AI agreement might arrange
initial equipment inspections and ongoing monitoring, including
reinspection after reconfiguration~\cite{harack2025verification}.
The FiRa programme provides a precedent for independent testing of
UWB conformance and interoperability~\cite{firaCertification}.
Witnessing also requires independent checks on the measurement bounds
and the installation.

For shared infrastructure, Eurostat's JOCONDE project distinguishes
membership obligations from responsibilities for each secure
multiparty computation~\cite{etti2026joconde}. Its proposals for joint
approval of privileged changes and independent audit~\cite{brito2026jocondetrust}
suggest a similar division of responsibilities for witnessing.
One institution could operate the witnesses while another checks
whether the measurement bounds still hold after a configuration change.

%% file: manuscript/limitations.tex
What would an independent auditor need to check in a working
datacentre? Several conditions that we assumed in the laboratory
would need to be verified on site.

\subsection{Limits of the laboratory evaluation}

We tested one installation with an assumed boundary. The finding
depended on how tightly we could bound changes in clock rate during
a radio exchange
(Section~\ref{sec:spatial-results}). The prototype also relies on
all four distance bounds being valid. We tested the check for one
faulty bound offline. Applying it throughout a session would require
checking every group of three witnesses for each appraisal cell
at renewal and closure.
A shared timing fault could still invalidate several bounds at once.

We assumed that each processor stayed within 100\,mm of the responder
and used synthetic reports to study interruptions in monitoring.
We also relied on the approved runtime to keep the work on the enrolled
GPU. The live test detected a substituted result after the worker
stopped. Whether the system would detect an operator relaying the
computation elsewhere while the worker remains active is still open.

\subsection{Testing in an operational datacentre}
\label{sec:deployment-profile}

A datacentre trial should begin with an independent custodian checking
the witness survey and measuring the separation between the responder
and each processor. Tests on both
sides of the hall boundary should compare radio bounds against
independent distance and time references under realistic operating
conditions. Inspectors should also test seals together with their
mounts~\cite{iaea2022safeguards} and measure how quickly the site
detects and reports detachment or witness movement.

Independent operation requires agreement on who controls witness
keys and approves configuration changes. One open question is how
witnesses can jointly generate fresh attestation challenges when
no single operator is trusted to supply them.

When GPUs are idle, the assessor should measure how much of the time
between inventory checks the observations cover. Under load, the
assessor should report the share of requests with verified GPU
assignment and full location coverage, and how often the evidence
arrives before the permit expires.

%% file: manuscript/future.tex
An assessor could extend these checks beyond the datacentre to look
for diversion in transit. Tracing GPU~G17 from the factory to the hall
would then involve linking observations across sites.

Neighbouring zones could share witnesses along their boundaries
to form a latticework across a city. At the receiving bay in
Figure~\ref{fig:zone-history}, for example, a carrier and a datacentre
operator could use the same observations to document a transfer of
custody.

As an asset moves between zones, successive credentials could form a
verifiable history. For GPU~G17, an assessor could compare observations
at dispatch and handover with shipment records~\cite{gs12022epcis},
then check that the same chip took part in the inference in
Figure~\ref{fig:assurance-relationships}. Several routes may fit those
observations, although a justified speed bound can rule out detours
that would take too long (Section~\ref{sec:coverage}). Continuous
coverage across zones would require identifying the same asset on
both sides of each transition and checking that the supported
intervals meet or overlap after allowing for clock uncertainty.

Once the hardware enters service, the same witnessing infrastructure
could inform authorisation decisions. Before granting an AI agent
access to a resource, an institution could require evidence linking
the request to the computation that generated it. Knowing where and
when that computation ran, together with independent evidence of who
operated the system, could help the institution assess what recourse
it would have in the event of misuse.

The precision required would depend on the decision. A jurisdictional
restriction may require only the country of execution, whereas a model
owner may need assurance that the entire inference ran in an approved
hall. To limit disclosure, local custodians could retain detailed
observations and issue a signed finding against the recipient's policy.

Common rules for expressing claims about place and time would let
institutions recognise evidence across jurisdictions while retaining
control over which issuers they trust and what assurance they require.

%% file: manuscript/conclusion.tex
Verifying an accelerator's location can help detect diversion.
Oversight of AI model deployment also requires evidence of which
processors produced a particular result. Given a trusted execution
path and a verified physical link between the responder and those
processors, we derived conditions under which discrete observations
establish that the processors remained in an approved region
throughout execution.

Our preliminary evaluation showed how an assessor can use the same
physical observations to verify several inference requests, provided
the evidence covers each request from start to finish. In practice,
clock uncertainty and possible movement between observations limit
how long that evidence remains useful. Continuous oversight therefore
depends on whether the installation can renew it in time.

By setting evidence requirements in advance, oversight bodies could
place the burden of demonstrating compliance on compute operators
and AI providers. Independent assessors could then check registered
runs between inspections and investigate gaps in coverage. Extending
oversight to all activity would require an independent way to detect
omitted runs. More broadly, interoperable location credentials could
extend digital trust infrastructure across jurisdictions by giving
institutions a shared way to verify where and when specific hardware
performed a computation.

%% file: manuscript/appendix.tex
\section{Details for Rechecking the Claim}

\subsection{Message bindings}
\label{app:records}

The session digest binds the registered procedure and processors, the
commissioned responder and region, the runtime's protected key and
instance identity, a fresh relying-party nonce, and digests of the
accepted references and policy. The signed checkpoint $P_j$
binds the session and predecessor to a fresh runtime nonce for the round.
Each ranging step commits to that checkpoint and the preceding radio
receipt. Authenticated ECDH and HKDF derive the step's STS key from
the accepted peer identities and step context~\cite{rfc5869}.
The signed checkpoint $Q_j$ commits to the resulting radio
history. The runtime hashes the witnesses' fresh challenge with
the session identifier, round number and checkpoint digest. It uses
this value to derive the GPU challenge in Section~\ref{sec:round}.
The CPU report commits to the signed runtime refresh
record, which includes the GPU evidence digest.

The witnesses commit to the bundle digest, references, policy and prior
decision along with the finding, coverage and renewal deadline.
The runtime checks eligibility on its protected clock.

\subsection{Conditional ranging bound}
\label{app:ranging-theory}

In a double-sided exchange, the witness $A$ sends a poll, the responder
$B$ sends a response, and $A$ sends a final message. At $A$, $R_A$ runs
from sending the poll to receiving the response, and $D_A$ from receiving
the response to sending the final message. At $B$, $D_B$ runs from receiving
the poll to sending the response, and $R_B$ from sending the response to
receiving the final message. The propagation-time estimate from
Decawave's construction~\cite{qorvo2015aps013} is
\begin{equation*}
 F(R_A,R_B,D_A,D_B)=\frac{R_AR_B-D_AD_B}{R_A+R_B+D_A+D_B}.
\end{equation*}
If each propagation interval is at least
$d/c$ and each endpoint's clock runs at a constant rate of at least
$\ell$ local time units per reference time unit, evaluating $F$ on the
measured durations and multiplying by $c/\ell$ bounds separation $d$
from above. This assumes matched, calibrated events and stationary
endpoints during the exchange.

For bounded rate variation, let $x_i$ be the four measured durations.
Each endpoint has a baseline rate in $[\ell,u]$ and a departure bounded
by $\eta<\ell$ during the exchange. Let $\epsilon$ bound marker and
calibration error in each elapsed interval, expressed in reference-time
units. With $A_\epsilon=(u+\eta)\epsilon$, the duration allowance is
\[
 \Gamma=A_\epsilon+\eta\max_i\frac{x_i+A_\epsilon}{\ell-\eta}.
\]
The separation bound is
\begin{equation}
 \frac{c}{\ell}F\bigl(\widetilde R_A+\Gamma,\widetilde R_B+\Gamma,
                      (\widetilde D_A-\Gamma)^+,(\widetilde D_B-\Gamma)^+\bigr).
 \label{eq:bounded-clock-distance}
\end{equation}
Here $x^+=\max(0,x)$ and the tildes mark measured durations. The ratio
increases with either round duration and decreases with either reply
duration, so these changes give an upper bound.

For each witness the prototype uses the smallest upper bound among
exchanges that pass the receiver and configuration checks. This
selection is sound if each eligible bound is conservative and the
observation window covers the selected exchange. A single underestimate
can therefore affect the whole round.

The independent-rate model in Figure~\ref{fig:assumption-sensitivity}
allows any interval to have any rate in $[\ell,u]$. It bounds each round
duration above by $\widetilde R/\ell+\epsilon$ and each reply duration
below by $(\widetilde D/u-\epsilon)^+$. These values are already in
reference-time units, so the distance bound is $c$ times $F$ evaluated
on them. This allows the slowest rate for a round and the fastest rate
for a reply on the same radio. The resulting bounds enlarge the second
acquisition's processor enclosure radius to 26.585\,m at the 1\,ns allowance.

\subsection{Reference time and late reports}
\label{app:reference-time}

For a local reading $x_0$, the accepted clock mapping gives a reference
interval $[r^-,r^+]$. For another local reading $x$, let $T(x)$ be its
possible reference times. If each unit of local elapsed time corresponds
to between $1-\rho$ and $1+\rho$ units of reference time, the endpoints of
$T(x)$ add the minimum and maximum of $(1\pm\rho)(x-x_0)$ to $r^-$ and
$r^+$, respectively. The execution bracket uses the earliest possible
start and latest possible completion.

In the laboratory the controller brackets a signed runtime reading
between sending a request and receiving its reply, allowing for
reference-clock error at both ends. The initial brackets for the
434-, 330- and 229-request sessions were 3.09, 4.55 and 21.60\,s
wide, respectively. Within a session, elapsed times use the same
runtime clock, so the shared offset cancels.

For a report whose earliest possible receipt is $t_{\mathrm{rep}}^-$,
subtract the detection and reporting delay bounds to obtain the earliest
possible change $t_{\min}=t_{\mathrm{rep}}^--\Delta_{\mathrm{det}}-
\Delta_{\mathrm{rep}}$. Withdraw affected coverage from that point.
An independently accepted log head and cutoff are needed to check
completeness. Where monitoring supplies continuity, closure waits
through the execution end plus both delay bounds and the maximum
width of a report's receipt-time bracket. An accepted restoration
ends withdrawal at its latest possible time and preserves the earlier gap.

Section~\ref{sec:binding-results} tests these rules using the retained
434-request session and synthetic signed monitoring records.

\begin{figure*}[!t]
 \centering
 \includegraphics[width=.92\textwidth]{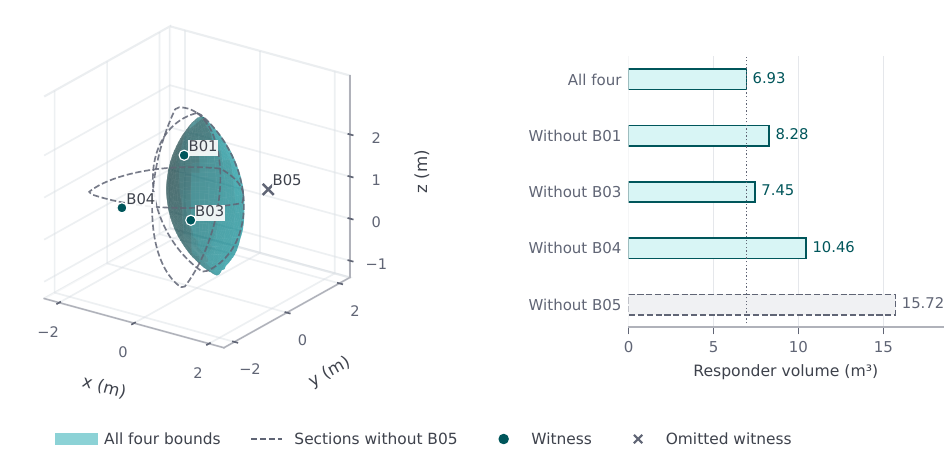}
 \caption{Contribution of each witness in the second acquisition. Left,
 the four-bound responder region with dashed cross-sections of the region
 obtained by omitting B05. Right, the estimated responder volume with
 all four bounds and with each bound omitted in turn.}
 \label{fig:annex-witness-constraints}
\end{figure*}

\subsection{Containment certificate}
\label{app:geometry-short}

Let $\lambda_i\geq0$ sum to one over the bounds for cell $L$. Set
\begin{equation}
 q=\sum_i\lambda_i p_i,\qquad
 r^2=\sum_i\lambda_i\bigl(\beta_i(L)^2-\|p_i-q\|^2\bigr).
 \label{eq:weighted-enclosure}
\end{equation}
For any $x\in\mathcal R_L$, expanding the weighted squared distances
$\sum_i\lambda_i\|x-p_i\|^2$ gives
$\|x-q\|^2+\sum_i\lambda_i\|p_i-q\|^2$.
The accepted bounds give $\|x-q\|^2\leq r^2$.
A feasible point certifies nonemptiness, and
$B(q,r+\delta)\subseteq Z$ certifies processor containment. The
calculation uses exact rational checks and outward rounding.

\begin{figure*}[!t]
 \centering
 \includegraphics[width=.92\textwidth]{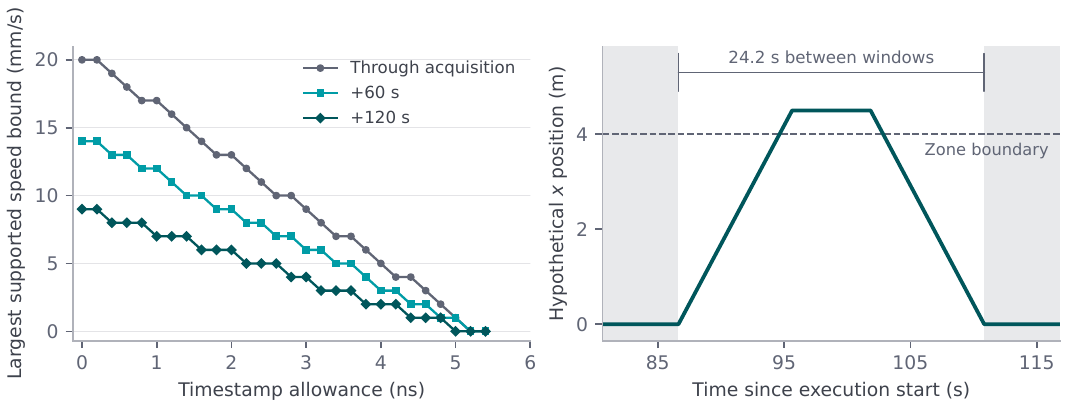}
 \caption{Motion and coverage with equal certificate weights.
 Left, the largest tested speed bound for containment through acquisition
 and for two durations afterwards. Right, a hypothetical path between
 saved observation windows (grey) with the zone boundary marked by dashes.}
 \label{fig:joint-sensitivity}
\end{figure*}

A certificate can be conservative. For the second round at 20\,mm/s
and a 1\,ns interval allowance, equal weights give a sphere of radius
3.954\,m that crosses the boundary. In an offline check we instead
used weights proportional to $(8,7,1,3)$ for B01, B03, B04 and B05.
The new sphere lies more centrally in the cube, so it fits even
with a slightly larger radius of 3.974\,m. This example certifies that
round alone. Figures~\ref{fig:assumption-sensitivity} and
\ref{fig:joint-sensitivity} retain equal weights throughout.

\subsection{Checking a completed request}
\label{app:request-verification}

The assessor first rechecks the parent session under the accepted
installation references and policy. This includes verifying the witness
decisions and their links through a supported \texttt{CLOSE} decision,
then checking the signed execution records committed to by the closing
bundle. The request statement identifies that session and commits to
its closure proof.

Using those execution records, the assessor matches the expected request
to its signed start and completion checkpoints and checks that the
returned output hashes to the completion record's commitment. The
start and completion give the request's execution interval. The assessor
checks its reference-time mapping and that the entire interval lies
within the location coverage justified by the parent session. An interval
extending past that coverage leaves the request inconclusive. Requests
within a session therefore share the session's location evidence.

\Needspace{6\baselineskip}
\subsection{Experimental parameters}
\label{app:experimental-parameters}

The assumed test volume is
$[-4,4]\times[-4,4]\times[-3,5]$\,m. The runtime and reference-clock
allowances are 1\,ms each with a 100\,ppm duration-ratio allowance.
The observation and hardware evidence ages are capped at 240\,s.

We compared eight tape distances with nominal UWB distances across all
120 board assignments. The closest match differed by 38.6\,cm RMS.
The correspondence remains provisional and the 250\,mm position allowance
is an appraisal assumption.

In Figure~\ref{fig:evidence-timing}, the tail at each threshold is the
total time in gaps of at least that length divided by the span between
the first and last records. Condition averages weight windows equally.
Latency quantiles interpolate at rank $(n-1)p$.
Table~\ref{tab:acquisition-breakdown} separates setup and receipt
handling from the time spent running the capture tool, which includes
startup and shutdown.

\input{data/evaluation-acquisition}

\Needspace{9\baselineskip}
\subsection{Contribution of each witness}
\label{app:witness-contribution}

We omit each witness's bound in turn from the second round.
Omitting B05 has the largest effect, increasing the volume of
possible responder positions from 6.93 to 15.72\,m$^3$
(Figure~\ref{fig:annex-witness-constraints}).

The second acquisition still admits responder position $(0,0,2.50)$\,m
with all four bounds. This leaves containment below an illustrative
2.40\,m ceiling inconclusive.

\subsection{Timing and movement together}
\label{app:joint-sensitivity}

We vary the interval error allowance and speed bound in 651 offline
appraisals of the second acquisition with the same certificate and
bounded-variation clock model. For another minute of coverage, the
largest tested speed bound is 12\,mm/s with a 1\,ns allowance and
6\,mm/s with a 3\,ns allowance (Figure~\ref{fig:joint-sensitivity}).
We test speed bounds from 0 to 20\,mm/s in 1\,mm/s steps.

The hypothetical path agrees with the retained bounds during the
observation windows and leaves the cube during the 24.2\,s gap.
This illustrates why the continuity claim also needs a bound on
movement between observations.

\subsection{Successive renewals and closure}
\label{app:repeated-renewal}

In three live runs with three renewals each, the witnesses supported
closure for execution intervals of 261.42--262.75\,s. In a longer
run with six renewals, the worker completed 1,157 requests in
516.90\,s. The permit expired during evidence delivery before the
final hardware reports could be obtained, so the witnesses issued
no credential. The execution log also exceeded the appraisal size limit.

\subsection{Research artifact}

The accompanying repository contains the prototype code and offline
tests. It also includes reduced datasets and scripts for reproducing
selected results and figures without access to the laboratory hardware.
\url{https://github.com/edurbrito-cyber/workload-location-attestation}.

%% file: data/evaluation-acquisition.tex
\begin{table}[!t]
\centering\small
\caption{Time spent collecting four links in Table~\ref{tab:renewal-breakdown}.
Each row gives the median over the two renewals.}
\label{tab:acquisition-breakdown}
\renewcommand{\arraystretch}{1.12}
\setlength{\tabcolsep}{4pt}
\begin{tabular}{@{}lr@{}}
\toprule
Component & Median (s)\\ \midrule
Initialisation and cleanup & 7.422\\
Pair setup and arming & 23.042\\
Capture-tool invocation & 16.591\\
Signed logs and configuration & 7.944\\
Chained receipt operations & 17.531\\
Other collection work & 0.339\\
\midrule
Four-link acquisition & 72.869\\
\bottomrule
\end{tabular}
\end{table}